%% file: slrtc.tex
\documentclass[runningheads]{llncs}

\usepackage[T1]{fontenc}
\usepackage{microtype}
\usepackage{amsmath,amssymb}
\usepackage{algpseudocodex}
\usepackage{booktabs}
\usepackage{siunitx}
\usepackage{graphicx}
\usepackage{todonotes}
\usepackage{pdflscape}
\usepackage{tabularx}
\usepackage{tikz}
\usetikzlibrary{arrows.meta,positioning}
\usepackage{placeins}
\usepackage[hidelinks]{hyperref}
\usepackage{orcidlink}

\newcolumntype{L}[1]{>{\raggedright\arraybackslash}p{#1}}
\newcolumntype{Y}{>{\raggedright\arraybackslash}X}

\input{solver-names}
\input{source-links}
\newcommand{\powerset}{\mathcal{P}}
\newcommand{\narrow}{\mathrm{\Delta}} 

\begin{document}

\title{\texorpdfstring{Totally Correct Local Solvers\\ for (Side-Effecting) Constraint Systems}{Totally Correct Local Solvers for (Side-Effecting) Constraint Systems}}
\titlerunning{Totally Correct Local Solvers}

\author{Kalmer Apinis \orcidlink{0009-0006-2395-6584}\and Simmo Saan \orcidlink{0000-0003-4553-1350}}
\authorrunning{K. Apinis, S. Saan}
\institute{University of Tartu, Tartu, Estonia\\
\email{\{kalmer.apinis, simmo.saan\}@ut.ee}}
\maketitle

\begin{abstract}
Local solvers let static analyzers compute information on demand, but ensuring that they terminate with correct results becomes difficult when dependencies emerge during computation and evaluating one constraint can update another unknown.
Widening and narrowing further complicate this interaction: the solver must force convergence while allowing earlier approximations to be refined.
We present six executable local solvers verified in Rocq and extractable to OCaml, and prove total correctness without requiring monotonicity, but assuming finitely many unknowns are queried, and right-hand-side evaluations terminate.
Under additional assumptions, the solvers compute least solutions; some variants can avoid giving up narrowing and one is guaranteed to return a fixpoint of the supplied narrowing operator. 
The performance of the new solvers is, on average, in line with handwritten solver implementations used in the Goblint static analysis framework.

\end{abstract}

\input{introduction}
\input{model}
\input{algorithms}
\input{specifications}
\input{proofs}
\input{extraction}
\input{evaluation}
\input{related-work}
\input{conclusion}

\bibliographystyle{splncs04}
\bibliography{references}

\clearpage
\appendix
\input{evaluation-appendix}
\input{adapter-assumptions}

\end{document}

%% file: solver-names.tex
\newcommand{\slrtc}{\textsc{SLR-TC}}
\newcommand{\solvervariant}[1]{\textsc{SLR-TC}\ensuremath{_{\mathrm{#1}}}}
\newcommand{\simple}{\solvervariant{S}}
\newcommand{\rbase}{\solvervariant{R}}
\newcommand{\rside}{\solvervariant{RS}}
\newcommand{\rdead}{\solvervariant{RD}}
\newcommand{\rfull}{\solvervariant{RDS}}
\newcommand{\nfixed}{\solvervariant{N}}

%% file: source-links.tex
\newcommand{\solverRepository}{https://github.com/kalmera/tc-solvers}
\newcommand{\solverRevision}{7527d598e393ec0df00a6226a9347743405b21ba}
\newcommand{\solverSourceBase}{\solverRepository/blob/\solverRevision}
\newcommand{\sourceIcon}{\includegraphics[height=.8em]{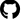}\nobreak\,}
\newcommand{\sourceAt}[3]{%
  \href{\solverSourceBase/#1\#L#2}{\sourceIcon\textnormal{#3}}}
\newcommand{\solverSource}[3]{\sourceAt{rocq/solvers/slr/#1}{#2}{#3}}
\newcommand{\sourceFile}[1]{%
  \href{\solverSourceBase/#1}{\sourceIcon\nolinkurl{#1}}}
\newcommand{\sourceDir}[1]{%
  \href{\solverRepository/tree/\solverRevision/#1}{\sourceIcon\nolinkurl{#1}}}
\newcommand{\sourceLink}[2]{%
  \if\relax\detokenize{#1}\relax
    \href{\solverRepository/tree/\solverRevision}{\sourceIcon\textnormal{#2}}%
  \else
    \href{\solverSourceBase/#1}{\sourceIcon\textnormal{#2}}%
  \fi}

%% file: introduction.tex
\section{Introduction}
\label{sec:introduction}

Fixpoint computation is a central component of static analyzers~\cite{CousotEtAl2005,HermenegildoEtAl2012,SaanEtAl2021,MonatOuadjaoutMine2023} and constraint systems are a standard interface to formalize fixpoint computation in static analysis~\cite{Kildall1973,CousotCousot1977}.
Each unknown represents information to be computed, and its right-hand side describes how that information depends on other unknowns.
A solver repeatedly evaluates right-hand sides until the stored values satisfy every requested constraint.

In simple dataflow problems, all unknowns and dependencies form a finite graph known before solving starts.
This is not true of many context-sensitive program analyses: evaluating one right-hand side may reveal a new context with additional dependencies.
A \emph{local solver} therefore starts from a query and discovers only the part of the constraint system needed to answer it~\cite{FechtSeidl1999,HofmannKarbyshevSeidl2010}.
This style of solving is used in Ciao and Goblint \cite{HermenegildoEtAl2012,SeidlVogler2021,SaanEtAl2021} and also occurs in on-the-fly model checking \cite{EnevoldsenLarsenSrba2019}.

Two further features complicate both the algorithm and its proofs.
First, abstract domains may contain infinite increasing chains.
Solvers then use \emph{widening} to force values to stabilize and may subsequently use \emph{narrowing} to regain some of the lost precision \cite{Bourdoncle1993,ApinisSeidlVojdani2013,AmatoEtAl2016}.
The solver may need to remember which of these stages an unknown has reached, and reevaluation may interleave this state with newly discovered work.

Second, evaluating a right-hand side may naturally affect more than one unknown.
In thread-modular analysis, for example, unlocks, global writes, and thread returns publish states that later locks, reads, and joins observe \cite{SchwarzErhard2024}.
In C, a \texttt{longjmp} sends states to runtime-selected \texttt{setjmp} locations that are not static control-flow successors~\cite{ErhardSchwarzEtAl2024}.
A \emph{semantic side effect} represents such publication by allowing one right-hand side to contribute a value to another unknown \cite{ApinisSeidlVojdani2012}.

Different static analysis tools may need different combinations of solver features, and, thus, a solver should support a wide range of features (R1) so that the tool can grow more easily, if needed.
A solver's public contract should distinguish termination and correctness from precision guarantees (R2), and state the assumptions for each.
Also, it would be desirable if a performant algorithm can be automatically extracted from formal proofs (R3) to minimize the probability of software bugs in the tool.

We address these requirements with the \slrtc{} solver family\footnote{Source repository: \url{https://github.com/kalmera/tc-solvers}.}, building on the SLR solvers~\cite{ApinisSeidlVojdani2013}.
We prove all six members totally correct in Rocq without assuming monotonicity, under the assumptions stated below. 
Precision guarantees assume additional hypotheses.
To our knowledge, these are the first local solvers combining widening, narrowing, and semantic side effects with machine-checked total-correctness proofs and extraction to practical OCaml.
Moreover, the performance is broadly in line with handwritten solvers with a similar feature set.
This paper makes the following contributions.
\begin{itemize}
\item We define Simple (\simple{}), parameterized Restarting (\solvervariant{R*}), and Narrowing Fixed Point (\nfixed{}) as executable Rocq programs.

\item We prove every family member totally correct when all possible evaluations stay within a finite set of unknowns, every right-hand-side evaluation finishes, and the value-update operator has a natural-number bound on their remaining changes.
Exact preconditions are given in Section~\ref{sec:specifications}.

\item Under monotonicity conditions for constraint systems, and when updates preserve common upper bounds, we prove that the returned solution, extended with bottom at unknowns it has not stored, is the least solution.
The additional condition is that an initially unqueried unknown whose value is bottom must produce only bottom direct results and side contributions, whatever the values of other unknowns (\emph{source strictness}).

\item We prove that \nfixed{} returns a narrowing fixpoint. 
%
%
The required monotonicity and update laws are stated in Sections~\ref{sec:specifications} and~\ref{sec:n-fixed-result}.

\item We extract the verified definitions to (unverified) OCaml and evaluate them against handwritten solvers present in Goblint.
\end{itemize}
Large language models GPT-5.4, GPT-5.5, GPT-5.6, and GPT 6 Astra by OpenAI were used for development of this paper in conjunction with \textsf{rocq-mcp}, the Model Context Protocol for the Rocq prover.

\paragraph{Structure of the paper.}
Section~\ref{sec:model} defines the constraint systems and common executable interface.
Section~\ref{sec:algorithms} presents the algorithms and the six family members.
Section~\ref{sec:specifications} states the semantic specifications and assumptions.
Sections~\ref{sec:total-proof} and~\ref{sec:precision} give the proof architecture and precision theorems.
Sections~\ref{sec:extraction} and~\ref{sec:evaluation} describe extraction, validation, and empirical evaluation.
Related work follows in Section~\ref{sec:related-work}; the conclusion and references follow.
Appendix~\ref{sec:evaluation-appendix} reports proof-checking costs and the extended benchmark evaluation.
Appendix~\ref{sec:adapter-assumptions} discusses the unchecked assumptions of the extracted OCaml solvers.

%% file: model.tex
\section{Constraint Systems}
\label{sec:model}

This section defines the constraint systems accepted by the solvers and their executable interface.
The goal is to solve the requested unknowns, with stored values covering direct results and side contributions.
The semantic specifications and laws assumed about the operations are given in Section~\ref{sec:specifications}.

\subsection{Domains and transfer trees}

Let $V$ be a type of unknowns with decidable equality.
Values belong to a join-semilattice $(D,\sqsubseteq,\sqcup,\bot)$.
Two values $a$ and $b$ are \emph{equivalent}, written $a\simeq b$, when $a\sqsubseteq b$ and $b\sqsubseteq a$.
The executable interface requires $\bot$, binary least upper bound, and a Boolean order test.

A constraint system $T$ maps every unknown $x$ to a \emph{strategy tree} $T(x)$, following the formalization of Hofmann~et~al.~\cite{hofmann2010pure} and extended by Tilscher~et~al.~\cite{TilscherGrassSeidl2026} and Kocal~et~al.~\cite{kocal2026same}.
We call $x$ the \emph{owner} of that tree.
Its constructors are:
\[
  t ::= \mathsf{Ret}(d)
      \mid \mathsf{Get}(x,k)
      \mid \mathsf{Side}(x,d,t)
      \mid \mathsf{Spawn}(x,t).
\]
$\mathsf{Ret}$ supplies the direct result $d\in D$ for the owner.
$\mathsf{Get}(x,k)$ reads $x\in V$ and continues with strategy tree $k(d)$ for the observed value $d\in D$.
$\mathsf{Side}(x,d,t)$ contributes $d\in D$ to $x\in V$ before continuing with strategy tree $t$.
$\mathsf{Spawn}(x,t)$ demands that $x\in V$ be solved without reading its value and continues with strategy tree $t$.
%
%
We assume that inductive trees are well-founded: every evaluation path terminates.
Solving starts from a finite list $I$ of requested unknowns (\emph{roots}).
%

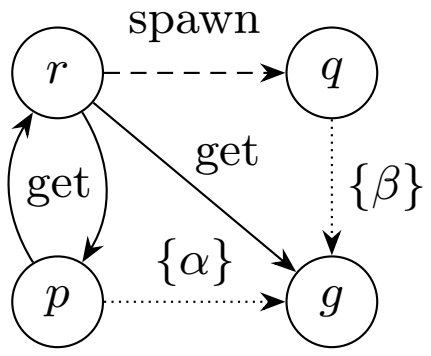
\begin{figure}[tb]
  \centering
  \begin{tabular}{cc}
\begin{minipage}[c]{0.68\textwidth}
$\begin{aligned}
T(r) &= \mathsf{Get}\ p\ (\lambda v_p.\,
          \mathsf{Spawn}\ q\ (
          \mathsf{Get}\ g\ (\lambda v_g.\,
          \mathsf{Ret}(v_p\cup v_g)))),\\
T(p) &= \mathsf{Get}\ r\ (\lambda\_.\,
          \mathsf{Side}\ g\ \{\alpha\}\ (\mathsf{Ret}\ \emptyset)),\\
T(q) &= \mathsf{Side}\ g\ \{\beta\}\ (\mathsf{Ret}\ \emptyset),\\
T(g) &= \mathsf{Ret}\ \emptyset.
\end{aligned}$
\end{minipage} &
\begin{minipage}[c]{0.25\textwidth}
\vspace{-2mm}
  \begin{tikzpicture}[
      >=Stealth,
      every node/.style={draw,circle,minimum size=6mm,inner sep=1pt},
      read/.style={->},
      spawn/.style={->,densely dashed},
      side/.style={->,densely dotted}]
    \node (r) {$r$};
    \node[right=12mm of r] (q) {$q$};
    \node[below=9mm of r]  (p) {$p$};
    \node[right=12mm of p] (g) {$g$};
    \draw[read,bend left=32] (r) to node[draw=none,left] {get} (p);
    \draw[read,bend left=32] (p) to (r);
    \draw[spawn] (r) to node[draw=none,above=-2mm] {spawn} (q);
    \draw[read] (r) to node[draw=none,above right] {get} (g);
    \draw[side] (p) to node[draw=none,above=-1mm] {$\{\alpha\}$} (g);
    \draw[side] (q) to node[draw=none,right] {$\{\beta\}$} (g);
  \end{tikzpicture}
\end{minipage} 
\end{tabular}
\caption{Running example.
Constraint system on the left and its interactions on the right. Solid arrows are reads, the dashed arrow is a spawn, and dotted arrows are the separate side contributions from $p$ and $q$.}
  \label{fig:running-example}
\end{figure}

\paragraph{Running example.}
Let $D=\powerset(\{\alpha,\beta\})$, ordered by inclusion, with union as join.
Consider four unknowns $r$, $p$, $q$, and $g$ with the constraint system and interaction graph in Figure~\ref{fig:running-example}.
The reads of $r$ and $p$ form a dynamically discovered cycle.
Note that, as $p$ does not use the read value of $r$, a $\mathsf{Spawn}$ could have been used instead of $\mathsf{Get}$ to remove the formal cycle.
Taking $r$ as a root also demands $q$.
Both $p$ and $q$ contribute to $g$, and $r$ reads the combined value stored for $g$.

\subsection{Updating values and ordering discovered work}
\label{sec:update-pol}

When an evaluation supplies a new input, a solver does not always store that input directly.
To reach a fixpoint in case of cycles, it calls a client-supplied \emph{update policy} which combines the input with the old stored value.
The policy may carry a \emph{phase}: private state recording, for example, whether this unknown is currently being widened or narrowed.
The common executable interface is
\[
  \mathit{update}(b,x,p,d,i)=(p',d'),
\]
where $b\in \textrm{Bool}$ distinguishes an owner's value from a source contribution, $x\in V$ identifies the relevant unknown, $p$ is the old phase, $d\in D$ the old value, and $i\in D$ the newly computed input.
The result contains the next phase $p'$ and the value $d'\in D$ to store.

To order recursively discovered work and to choose where convergence must be enforced on a dependency cycle, unknowns receive distinct natural-number \emph{ranks} when first observed.
The queue processes its greatest rank first.
Existing ranks never change.
The default policy assigns consecutive ranks in \sourceAt{rocq/solvers/slr/common/DiscoveryOrder.v}{51}{discovery order}.
Simple and Restarting also permit an injective fixed numbering. 

A \emph{controlled point} is an unknown whose new inputs pass through the update policy instead of being stored directly.
A read from owner $s$ to target $t$ marks $t$ as controlled when $\mathit{rank}(t)\leq\mathit{rank}(s)$.
A side effect from $s$ to $t$ controls $s$ when $\mathit{rank}(s)\leq\mathit{rank}(t)$.
Consequently every discovered dependency cycle has a controlled point.
In the running example, first discovery ranks $r$ before $p$; the back-read from $p$ therefore makes $r$ the controlled point of their cycle.

%% file: algorithms.tex
\section{The Solver Family}
\label{sec:algorithms}

All six family members discover unknowns on demand, store side contributions by source, and order work by rank.
They differ in when update phases are reset and when decreasing inputs are processed.
An \emph{episode} groups repeated evaluations of one owner, possibly interrupted by higher-ranked work.
The executable definitions record suspended evaluations explicitly, so calls and returns are represented by solver steps.
We first explain Simple and Restarting, then the publication and retry rules of Narrowing Fixed Point.

\subsection{Shared state and control}

The state contains the value map $\sigma\in V \hookrightarrow D$, source contribution cells $c\in (V\times V)\hookrightarrow D$, reader sets $R\in V\to 2^{V}$, a queue $Q$ that stores each unknown at most once and selects the greatest rank, stable ranks, controlled points, and update phases.
The set $R(x)$ records the owners that have read $x$.
Missing values and cells denote $\bot$ for executable lookup.
An unknown is \emph{materialized} once it has a value-map entry.
%

For a source $s$ and target $x$, $c(s,x)$ is the stored contribution and $\mathit{side}_c(x)=\bigsqcup_s c(s,x)$ is their finite join, called the incoming \emph{aggregate} of $x$.
During each evaluation, a record called a \emph{frame} $F$ holds temporary state, including a local map that joins repeated emissions to each target.
Simple and Restarting publish the cumulative input through the side-update policy at each side event; \nfixed{} publishes it after evaluation.
%
%
Restarting and \nfixed{} also track the targets of previous and current evaluations and record when side phases must be reset.

A read registers its owner in $R(x)$ when it occurs.
Writing a changed value \emph{invalidates} its readers: they are added to the queue for reevaluation, and the reader set is cleared.
\[
 \mathsf{write}(x,d):\quad
 \sigma(x)\gets d;\ Q\gets Q\cup R(x);\ R(x)\gets\emptyset.
\]
At the end of an evaluation, an owner-value, or \emph{ordinary}, commit joins the direct result with incoming side contributions.
If the owner is controlled, the update policy mediates the change; otherwise the joined input is written directly.
A side-cell commit uses its own update phase to update $c(s,t)$ and schedules target work when its aggregate changes.

Roots are observed from left to right, draining discovered queue work before proceeding to the next root.
Within an evaluation, $\mathsf{DemandOrSuspend}(s,x)$ solves a fresh higher-ranked target recursively; otherwise it materializes or schedules the target as needed.
A \emph{continuation} records where the interrupted evaluation should resume.
After a commit, the solver processes queued higher-ranked work.
If the owner's own value change invalidated one of its reads, it must be evaluated again.
$\mathsf{Begin}$ selects its phase and clears evaluation-local inputs; $\mathsf{Commit}$ publishes the direct result and, where enabled, obsolete-side inputs; $\mathsf{Finish}$ performs the phase resets due when the current recursive call finishes.
Figure~\ref{fig:common} summarizes this Simple/Restarting skeleton.
\nfixed{} modifies its publication and commit steps as described below.

\begin{figure}[t]
\scriptsize
\algrenewcommand\alglinenumber[1]{\tiny\normalfont #1:}
\algrenewcommand\textproc{\textsf}
\makeatletter
\algdef{SE}[MATCH]{Match}{EndMatch}[1]{%
  \algpx@startCodeCommand\algpx@startIndent\textbf{match} #1 \textbf{with}%
}{\algpx@startEndBlockCommand\algpx@endIndent\textbf{end match}}
\algdef{SE}[CASE]{Case}{EndCase}[1]{%
  \algpx@startCodeCommand\algpx@startIndent #1 $\Rightarrow$%
}{}
\algtext*{EndCase}
\pretocmd{\Match}{\algpx@endCodeCommand}{}{}
\pretocmd{\Case}{\algpx@endCodeCommand}{}{}
\pretocmd{\EndMatch}{\algpx@endCodeCommand[0]}{}{}
\pretocmd{\EndCase}{\algpx@endCodeCommand[1]\algpx@endIndent}{}{}
\makeatother
\begin{algorithmic}[1]
\Procedure{Solve}{$I$}
  \ForAll{$x\in I$, from left to right}
    \State $\mathsf{Observe}(x)$; $\mathsf{Demand}(x)$
    \While{$Q\neq\emptyset$}
      \State $\mathsf{SolveOne}(\mathsf{popMax}(Q))$
    \EndWhile
  \EndFor
\EndProcedure
\Statex
\Procedure{SolveOne}{$s$}
  \State $F\gets\mathsf{Begin}(s)$
  \Repeat
    \State $(d,F)\gets\mathsf{Evaluate}(s,T(s),F)$
    \State $(F,\mathit{repeat})\gets\mathsf{Commit}(s,d,F)$
    \While{$Q\neq\emptyset$ and $\mathsf{maxRank}(Q)\geq\mathit{rank}(s)$}
      \State $\mathsf{SolveOne}(\mathsf{popMax}(Q))$
    \EndWhile
  \Until{$\neg\mathit{repeat}$}
  \State $\mathsf{Finish}(s,F)$
\EndProcedure
\Statex
\Function{Evaluate}{$s,t,F$}
  \Match{$t$}
    \Case{$\mathsf{Ret}(d)$}
      \State \Return $(d,F)$
    \EndCase
    \Case{$\mathsf{Get}(x,k)$}
      \State $\mathsf{Observe}(x)$; $\mathsf{DemandOrSuspend}(s,x)$
      \If{$\mathit{rank}(x)\leq\mathit{rank}(s)$}
        \State mark $x$ controlled
      \EndIf
      \State $R(x)\gets R(x)\cup\{s\}$
      \State \Return $\mathsf{Evaluate}(s,k(\sigma(x)),F)$
    \EndCase
    \Case{$\mathsf{Side}(x,d,t')$}
      \State $\mathsf{Observe}(x)$; join $d$ into $F$'s side value for $x$
      \If{$\mathit{rank}(s)\leq\mathit{rank}(x)$}
        \State mark $s$ controlled
      \EndIf
      \State publish $c(s,x)$; demand $x$ if its aggregate changes
      \State \Return $\mathsf{Evaluate}(s,t',F)$
    \EndCase
    \Case{$\mathsf{Spawn}(x,t')$}
      \State $\mathsf{Observe}(x)$; $\mathsf{DemandOrSuspend}(s,x)$
      \State \Return $\mathsf{Evaluate}(s,t',F)$
    \EndCase
  \EndMatch
\EndFunction
\end{algorithmic}
\caption{Simple/Restarting demand-and-commit skeleton. \label{fig:common}}
\end{figure}

\subsection{Simple and Restarting}

The \simple{} solver stores one ordinary phase for each owner and one phase for each source cell.
Both persist for the entire run.
Each invocation clears only evaluation-local side-effect values.
If the owner invalidates itself, it is popped again as another invocation, using the existing phases.
Since emitted-target sets are not retained across evaluations, obsolete contributions are not withdrawn.

Restarting solvers are motivated by examples like nested-loop by Halbwachs--Henry~\cite{HalbwachsHenry2012} where \simple{} does not find the precise bound. 
Inner loops require wideinging to accelerate convergence but new information from the outer loop should not be added via widening. 
All four Restarting solver variants group repetitions of an owner into an episode.
Their ordinary phase is initialized on episode entry and retained only across repetitions of that episode.
Restarting (\rbase{}) adds only this behavior to \simple{}.
Two independent compile-time features then control whether source-cell phases are reset when the surrounding recursive work finishes ($RS$) and whether an obsolete source contribution receives $\bot$ as its next update input when the latest evaluation no longer emits to that target ($RD$, \emph{dead-side elimination}).
By default, \rbase{} does not requeue controlled owners on change.

\subsection{A concrete widening/narrowing policy}
\label{sec:onebox}

The total-correctness proof allows any update operation satisfying the laws in Section~\ref{sec:update-laws}.
For the narrowing-fixpoint result, we use the update policy \sourceAt{rocq/common/BoxUpdate.v}{47}{\texttt{OneBoxUpdate}}~\cite{CousotCousot1977,ApinisSeidlVojdani2013}.
Let the phase set be $P:=\{\mathsf{BoxW},\mathsf{BoxN},\mathsf{Widen}\}$.
We take $\mathit{initial\_phase}(\_,\_):=\mathsf{BoxW}$ and define
\[
  \mathit{update}(\_,\_,p,d,i):=
  \begin{cases}
    (\mathsf{BoxN},\,d\,\narrow\,i)
      & p\in\{\mathsf{BoxW},\mathsf{BoxN}\},\ i\sqsubseteq d,\\
    (\mathsf{BoxW},\,d\,\nabla\, i)
      & p=\mathsf{BoxW},\ i\not\sqsubseteq d,\\
    (\mathsf{Widen},\,d\,\nabla\, i)
      & \text{otherwise}
  \end{cases}
\]
The policy widens in $\mathsf{BoxW}$ until an input below or equivalent to the old value starts narrowing in $\mathsf{BoxN}$.
An increasing or incomparable input in $\mathsf{BoxN}$ switches to $\mathsf{Widen}$, which never narrows again.
%
%

\subsection{Narrowing Fixed Point}
\label{sec:n-fixed-algorithm}

The \nfixed{} solver uses first discovery ordering and the Restarting features, with two changes to publication and reevaluation.
First, it accumulates side events locally and publishes their joined inputs after the right-hand side finishes.
Every changed source--target cell queues its source and every changed aggregate also schedules the target.

Second, before committing a controlled owner, it drains pending work strictly above that owner's rank and then reevaluates the owner once.
After each nested evaluation returns, it checks for further higher-ranked work before starting this reevaluation.
When no higher work remains, a queued owner is also reevaluated before commit, because its reads or published cells may have changed.
These retries clear the owner's queue entry and evaluation-local data while retaining its ordinary update phase.
Committing a changed ordinary value schedules its registered readers and, by default, also its owner, retaining the update's returned phase while processing the resulting work.
The additional retries and requeueing of controlled owners on change ensure final narrowing fixedness under the assumptions of Section~\ref{sec:n-fixed-result}.

\subsection{Solver family summary}

In the introduction, we stated a requirement (R1) that solvers should offer a wide range of features. All \slrtc{} solvers support local solving, dynamic dependencies, semantic side effects, spawns without adding a dependency, and infinte-height semilattices through widening and narrowing (via, e.g., \sourceAt{rocq/common/BoxUpdate.v}{47}{\texttt{OneBoxUpdate}}) for both normal and side-effects.

Table~\ref{tab:variants} summarizes the differences in the six members.
All six share total-correctness and leastness results under the assumptions stated below; \nfixed{} additionally has the narrowing-fixpoint guarantee.

\begin{table}[tb]
\caption{Six family members from three solver algorithms.
%
}
\label{tab:variants}
\footnotesize
\setlength{\tabcolsep}{3pt}
\renewcommand{\arraystretch}{1.15}
\begin{tabularx}{\textwidth}{@{}L{.2\textwidth}L{.3\textwidth}L{.25\textwidth}X@{}}
\toprule
Variant & Ordinary phase & Side phase & Obsolete input \\
\midrule
\simple & Persistent & Persistent & Retained \\
\rbase & Fresh per episode & Persistent & Retained \\
\rside & Fresh per episode & Scoped reset & Retained \\
\rdead & Fresh per episode & Persistent & Bottom \\
\rfull & Fresh per episode & Scoped reset & Bottom \\
\nfixed & Fresh per episode; retained across retries
 & Scoped reset & Bottom \\
\bottomrule
\end{tabularx}
\end{table}

%% file: specifications.tex
\section{Semantic Specifications and Assumptions}
\label{sec:specifications}

This section defines what it means to solve the constraint systems and states the laws assumed by the correctness and precision results.

\subsection{Observations and source-indexed contributions}
\label{sec:observations}

An observation of a transfer tree evaluation records four components:
\[
  o=(\mathit{direct}(o),\mathit{reads}(o),
     \mathit{sides}(o),\mathit{spawns}(o)).
\]
The \textit{direct} component is a domain element of type $D$.
The \textit{reads} and \textit{sides} components are lists that target/value pairs from type $V\times D$, and \textit{spawns} is a component that contains a list of targets of type $V$.
These components are lists because the same target may occur more than once and order can affect the continuation chosen by a later read.
The structural relation $t\Downarrow o$ follows one path through $t$.
Given a total valuation $\rho:V\to D$, we write $t\Downarrow_\rho o$ when additionally every recorded read $(x,d)$ satisfies the exact equality $d=\rho(x)$.
For a solver state $s$ with partial value map $\sigma_s$, a \emph{replay} $t\Downarrow_s o$ is the same structural observation $t\Downarrow o$, with $x\in\operatorname{dom}(\sigma_s)$ and $d=\sigma_s(x)$ for every recorded read $(x,d)$.
Thus replay requires stored read values, whereas $t\Downarrow_\rho o$ uses a total valuation.\
%
General observations need not come from a single unchanging valuation: two reads of the same unknown may see different values during an execution.
The owner of an observation is the source of all its side events.
Keeping that identity allows a solver to improve one source's contribution without losing contributions from other sources.

For example, if $\rho(r)=\{\beta\}$, we have
$
  T(p)\Downarrow_\rho
  \bigl(\emptyset,\ [(r,\{\beta\})],\ [(g,\{\alpha\})],\ []\bigr).
$
The owner $p$ reads $\{\beta\}$ from $r$, contributes $\{\alpha\}$ to $g$, returns $\emptyset$, and performs no spawns.
The read is recorded even though its value does not affect the result.

\subsection{Post-solutions, leastness, and finite support}

A valuation $\rho$ is a \emph{post-solution} of the constraint system $T$ on a list $S$ when, for every $x\in S$ and every observation $T(x)\Downarrow_\rho o$,
\begin{align*}
  \mathit{spawns}(o)&\subseteq S,\\
  \mathit{direct}(o)&\sqsubseteq\rho(x),\\
  d&\sqsubseteq\rho(y)
    &&\text{for every }(y,d)\in\mathit{sides}(o).
\end{align*}
Thus correctness quantifies over both the owner's direct constraint and all semantic contributions produced on the path selected by $\rho$.
Spawns affect which unknowns must be solved but impose no additional value inequality.

A post-solution $\rho$ is \emph{least on} $S$ if $\rho(x)\sqsubseteq\rho'(x)$ for every $x\in S$ and every post-solution $\rho'$ on $S$.
For the running example the least solution maps $g$ and $r$ to $\{\alpha,\beta\}$ and maps the direct-result-only unknowns $p$ and $q$ to $\emptyset$.

A system is \emph{finitely supported} from roots $I$ if there is a duplicate-free list $S$ containing $I$ such that every $\mathsf{Get}$, $\mathsf{Side}$, and $\mathsf{Spawn}$ target on every path of $T(x)$ belongs to $S$ whenever $x\in S$.
The support need not equal the set actually discovered by a run, and the solver need not enumerate it.

\subsection{Laws for client operations}
\label{sec:update-laws}

The domain proof interface states reflexivity, transitivity, leastness of $\bot$, and the least-upper-bound laws.
For the update interface $\mathit{update}(b,x,p,d,i)=(p',d')$ of Section~\ref{sec:update-pol}, the termination proof assumes four semantic properties.
First, updates are sound: $i\sqsubseteq d'$.
Second, equivalent old values and inputs produce equivalent outputs.
Third, if an update returns a value equivalent to the old value---we call this \emph{stuttering}---then repeating it in the returned phase at equivalent old values and inputs also stutters.
Finally, every phase/value pair has a \emph{update credit} $\mu(p,d)\in\mathbb{N}$ that never increases under an update and strictly decreases whenever value changes.
Equivalent values have the same credit in the same phase.
%

For leastness, the \textit{update} definition must also preserve common upper bounds: if $d\sqsubseteq u$ and $i\sqsubseteq u$, then $d'\sqsubseteq u$.
Suppose that the domain has a natural-number measure which strictly decreases on every strict ascent, a constructive form of finite height.
Then the canonical join update $d'=d\sqcup i$ satisfies both interfaces, with remaining lattice height as its termination credit.

The ranks generated from a finite support have a finite bound.
Also, the executable finite-set and finite-map implementations must satisfy their membership, enumeration, lookup, and update laws.
These collection laws, like the domain, update, and rank laws, are explicit theorem parameters.

\subsection{Operational monotonicity}
\label{sec:monotonicity}

Precision results compare observations, including evaluations interleaved with other work.
For lists of valued events, write $E\preceq E'$ when each $(x,d)\in E$ has some $(x,d')\in E'$ with $d\sqsubseteq d'$.
The matching events need not occur at the same list position.
We write $o\preceq_{\cap}o'$ when for every target read by both observations every value read in $o$ is below every value read in $o'$.

For any two observations $o,o'$ of the same owner, \emph{dependency monotonicity} requires that $o\preceq_{\cap}o'$ implies inclusion of the read-target set of $o$ in that of $o'$.
\emph{Value monotonicity} requires that $\mathit{reads}(o)\preceq\mathit{reads}(o')$ implies ordered direct results, $\mathit{sides}(o)\preceq\mathit{sides}(o')$, and inclusion of spawn targets.
We call transfer functions \emph{operationally monotone} when both conditions hold.
Leastness requires these conditions on the finite support; the narrowing-fixpoint theorem requires them for every owner.

\subsection{Source strictness for leastness}
\label{sec:source-strictness}

To obtain a post-solution on the whole support from a local run, we need a condition on unknowns that may never be discovered.
For the leastness result, we require that a owner with bottom value must produce only bottom direct results and side contributions, regardless of the values at other unknowns.
Thus, non-strict unknowns must be included among the roots.

In the running example, $p$ and $q$ emit nonbottom contributions even when their own values are bottom.
The leastness theorem therefore applies with roots $[r,p,q]$, without requesting $g$.

%% file: proofs.tex
\section{Total-Correctness Proof}
\label{sec:total-proof}

Total correctness combines two obligations: execution reaches a final state, and that state satisfies the requested constraints.
This section first states the public results and then explains the common proof structure.

The verified algorithms are deterministic small-step machines.
A configuration $C=(s,\kappa)$ consists of concrete solver state $s$ and a control state $\kappa$ that represents the current transfer, owner frame, or continuation.
For system $T$, write $C\longrightarrow_T C'$ for one executable transition.
The initial configuration contains the root list and empty maps, sets, ranking, and queue.
A terminal configuration has processed every root, has empty continuation and queue work, and projects to a final state.
The semantic predicate $\mathsf{terminates}(T,I,s)$ holds when the initial configuration reaches such a terminal state $s$.
The executable $\mathsf{solveFuel}(n,T,I)$ performs at most $n$ transitions and returns either the final state or out-of-fuel.
This separation permits partial correctness to be stated without assuming termination and permits termination to be proved without baking an arbitrary fuel formula into the algorithm.

\subsection{Total-correctness statements}

A final state is correct for roots $I$ when each root is solved and replaying its completed transfer evaluation proves both its direct inequality and all emitted side inequalities from Section~\ref{sec:specifications}.
Every replayed read must find a stored value.

Throughout this section and Section~\ref{sec:precision}, fix executable domain, update, stable-rank, set, and map modules satisfying the laws of Section~\ref{sec:specifications}, including the natural-valued update credit and the finite-support rank bound.
Transfer functions are well-founded strategy trees.
Additional upper-bound and widening/narrowing assumptions are stated where used below.

The following four results apply to all six members in Table~\ref{tab:variants}.
Let $\mathsf{Finite}(T,I)$ abbreviate a finite-support witness and let $\mathsf{Correct}(T,I,s)$ denote final-state correctness.
The Rocq proofs follow the same order: \texttt{semantic\_termination}, \texttt{sufficient\_fuel}, \texttt{successful\_run\_correct}, and the corollary \texttt{total\_correct}, for
\solverSource{simple/Theorems.v}{33}{Simple},
\solverSource{restarting/Theorems.v}{49}{Restarting}, and
\solverSource{narrowing_fixed_point/Theorems.v}{47}{Narrowing Fixed Point}.

\begin{theorem}[Semantic termination]
\label{thm:termination}
If $\mathsf{Finite}(T,I)$, then there exists $s$ such that $\mathsf{terminates}(T,I,s)$.
\end{theorem}

\begin{theorem}[Sufficient fuel]
\label{thm:sufficient-fuel}
If $\mathsf{Finite}(T,I)$, then there exist $n$ and $s$ such that $\mathsf{solveFuel}(n,T,I)=\mathsf{Some}(s)$.
\end{theorem}

\begin{theorem}[Successful-run correctness]
\label{thm:successful-run-correctness}
If $\mathsf{solveFuel}(n,T,I)=\mathsf{Some}(s)$, then $\mathsf{Correct}(T,I,s)$.
\end{theorem}

\begin{corollary}[Total correctness]
\label{cor:total-correctness}
If $\mathsf{Finite}(T,I)$, then some executable run returns a correct final state.
\end{corollary}

\subsection{Common invariants}

The proofs share five categories of invariants, specialized to each machine's control and publication rules.

\paragraph{Discovery invariants.}
Every observed unknown has one stable rank.
Ranks are injective, existing lookups are preserved by observation, and all generated ranks are bounded by a number derived from the finite support.
The empty rank state is valid and each step extends rather than rewrites it.

\paragraph{Queue and control invariants.}
Every queue member, frame owner, and unknown stored in a continuation is ranked.
The queue contains no duplicates and popping returns the unknown with the maximal rank.
A suspended lower-ranked owner is resumed only after its higher-ranked child and the relevant higher-or-equal queue segment have been processed.
These facts make the recursive pseudocode in Figure~\ref{fig:common} correspond to finite nested scopes in the small-step machine.

\paragraph{Support invariants.}
Every key in the value, phase, contribution, reader, target, and reset maps lies in the support.
So do queue members, active owners, and the targets embedded in the remaining transfer tree and continuation.
Support preservation is proved structurally from the finite-system witness.
This invariant turns finiteness of the semantic system into finiteness of every resource counted by the termination measures.

\paragraph{Progress invariants.}
Materialized and started unknowns are accounted for as solved, active, or queued.
Each requested root is either already solved or has live work capable of completing it.
A change never loses work: all registered readers are enqueued before their reader set is cleared.
At terminal control, the latter alternatives are impossible, leaving every root solved.

\paragraph{Evaluation histories.}
An active frame records the prefix already executed and a completed frame has a semantic summary: direct result, read values, side effects, spawns, and the reader registrations or pending work that justify those observations.
Histories are stable under irrelevant store changes.
When a relevant value changes, invalidation prevents an old summary from being used as if it were current.
The histories are proof-only; extracted states contain only the data needed to run the solver.

\vspace{1em}
Each executable transition preserves this conjunction.
The case split depends on the definition: Restarting adds episode targets and optional reset registrations; \nfixed{} additionally accounts for publishing all side contributions before processing their targets and for reevaluations before an ordinary commit.

\subsection{Termination architecture}

Termination is not obtained from finite support alone: the values of a finite set of unknowns may still change forever, and administrative steps do not necessarily change a value.
The proof combines discovery, ranking, structural evaluation, and finite update credits.

\subsubsection{Finite discovery.}

For support $S$, take
$
  U_S(s)=|\{x\in S\!\mid\!\mathit{rank}_s(x)\text{ is undefined}\}|.
$
Rank extension makes $U_S$ nonincreasing.
Observing a fresh supported unknown strictly decreases it.
For Simple and Restarting, well-founded induction on $U_S$ reduces the main proof to intervals in which no new rank is revealed.
The \nfixed{} proof combines support preservation with the counts of missing store entries and pending work described below.
Root processing has a second elementary structural measure: the number of unprocessed initial queries.
The machine stores these queries in \emph{seed continuations}; a seed step either consumes one query or triggers a strictly smaller discovery case.

\subsubsection{Ranked owner work.}

Fix an observed owner $x$.
Fresh higher-ranked dependencies are solved in a nested scope.
Queue ordering ensures that work of rank at least $\mathit{rank}(x)$ is drained before $x$ returns.
Induction over the finite rank bound reduces termination of $x$ to termination of higher ranks.

Within one evaluation, every $\mathsf{Ret}$, $\mathsf{Get}$, $\mathsf{Side}$, or $\mathsf{Spawn}$ constructor descends in the well-founded transfer tree before either continuing or suspending.
Explicit continuations make this structural decrease visible in the machine.
Queue insertion is not itself a problem: an insertion which creates future work is causally tied to discovery, marking an unknown controlled, or a changed value.

\subsubsection{Repeated owner evaluations.}

An owner may be evaluated repeatedly.
We call one complete evaluation followed by its commits an \emph{owner round}.
The proof assigns a finite lexicographic resource vector to the current round.
Each component is a natural number obtained from finite support, phase credits, and the active frame.
More significant decreases may pay for replenishing later resources.

For \simple, materializing a fresh value consumes the unmaterialized-variable component, marking an unknown as controlled consumes the uncontrolled-variable component, and every changed controlled update consumes summed remaining ordinary/side credit.
A step consuming none of them is \emph{unpaid}; a separate causal argument shows that a complete owner round cannot consist of infinitely many unpaid structural steps.

For every Restarting variant, ordinary phases are recreated, so a global sum of persistent ordinary credits is insufficient.
The measure instead follows the active frame.
The first-round indicator pays for entering the episode; each owner can be marked controlled only once; update laws bound ordinary and source-cell changes; and the finite target set bounds reset and dead-side work.
If a child interrupts the owner, rank induction completes the child before the same owner measure is resumed.

For \nfixed{}, changed publications and ordinary commits consume the corresponding update credits.
The retry measure additionally counts pending ranked work: each completed higher child leaves work below its own rank, so successive children strictly decrease this account before the source is replayed.
Table~\ref{tab:measures} records the resource orders.
\begin{table}[t]
\caption{Owner-round resources, from most to least significant.}
\label{tab:measures}
\small
\begin{tabularx}{\textwidth}{@{}L{.18\textwidth}X@{}}
\toprule
Members & Lexicographic components \\
\midrule
\simple & Unmaterialized variables; uncontrolled variables;
 summed controlled ordinary/side credit. \\
\solvervariant{R*} & First-round indicator; unmaterialized variables; marking the owner controlled;
 source-side credit; target-side reset credit; active ordinary credit. \\
\nfixed & Unmaterialized variables; marking the owner controlled; source-side credit;
 target-side reset credit; active ordinary credit; remaining higher-ranked work. \\
\bottomrule
\end{tabularx}
\end{table}
Finite ranked draining and structural processing of the root list complete the driver, proving Theorem~\ref{thm:termination}.

\subsection{From histories to final-state correctness}

%
For a completed owner $x$, its history supplies a replay derivation for $T(x)$ using the values actually read.
The direct commit is sound because the update output is above its input, which includes the replayed direct result and the current incoming aggregate.
Each side-cell commit is likewise above its evaluation-local joined side-effect value.

The subtle case is a history whose read subsequently changes.
Suppose $x$ read $y$.
The read registers $x\in R(y)$ before completion.
If $\sigma(y)$ changes, the write operation schedules $x$ and removes the registration.
Therefore a terminal state cannot retain a completed, supposedly current history of $x$ whose read value differs from the terminal value of $y$: either the registration remains and the values agree, or $x$ is live in the queue or control.
The progress invariant excludes the latter at termination.

Source-indexed effects use the same argument at two levels.
A completed source history establishes that its emitted values are below its cells.
The target aggregate joins every cell and is therefore above every contribution.
Dead-side elimination in \rdead{}, \rfull{}, and \nfixed{} identifies prior targets not emitted by the new evaluation and supplies bottom through their update policy.
Completed-history invariants justify the final emitted-side inequalities.
Contributions from other sources remain untouched.

At terminal control every requested root has a current summary.
Replaying that summary against the terminal store proves the direct and side inequalities, which is $\mathsf{Correct}(T,I,s)$.
This establishes the semantic terminal-state lemma.
The executable runner iterates the same transition function, so a successful fuelled result reaches such a terminal state, proving Theorem~\ref{thm:successful-run-correctness}.
Conversely, a finite semantic derivation has a finite length; choosing at least that much fuel yields its final state and proves Theorem~\ref{thm:sufficient-fuel}.
Corollary~\ref{cor:total-correctness} follows without adding assumptions.

\section{Precision Results}
\label{sec:precision}

Beyond total correctness, we establish leastness for all six solvers, ordinary fallback freedom for \solvervariant{R*}, and a narrowing-fixpoint result \nfixed{} under separate additional assumptions.

\paragraph{Least solutions.}
\label{sec:leastness}
Under operational monotonicity and source strictness from Section~\ref{sec:specifications}, updates that preserve common upper bounds yield a least solution on the finite support when the returned store is completed with bottom at absent unknowns.
Join updates on a constructive finite-height domain provide the canonical instance.
The corresponding Rocq result is \texttt{total\_least\_solution}:
\solverSource{simple/Theorems.v}{76}{Simple},
\solverSource{restarting/Theorems.v}{106}{Restarting}, and
\solverSource{narrowing_fixed_point/Theorems.v}{103}{Narrowing Fixed Point}.

\paragraph{Narrowing fixpoints.}
\label{sec:n-fixed-result}
For \nfixed{}, the guarantee concerns the returned state.
Write $\sigma_s$ and $c_s$ for the value and contribution maps of a final state $s$.
We use the replay relation $T(x)\Downarrow_s o$ of Section~\ref{sec:observations}; the incoming aggregate $\mathit{side}_{c_s}(x)$ is the join of stored source contributions from Section~\ref{sec:algorithms}.
The widening/narrowing laws require $a\nabla b$ to be an upper bound of $a$ and $b$, and $b\sqsubseteq a$ to imply $b\sqsubseteq(a \,\narrow\, b)\sqsubseteq a$.
For \nfixed{}, widening must also be stable on covered inputs: $b\sqsubseteq a$ implies $a\nabla b\simeq a$.
We can prove the following theorem.
\begin{theorem}[Narrowing fixpoint]
\label{thm:n-fixed}
Use the policy of Section~\ref{sec:onebox} with the widening/narrowing laws, covered-input stability, and enabled controlled-owner requeue, and assume widening respects equivalent inputs: $b\simeq b'$ implies $a\nabla b\simeq a\nabla b'$.
If $T$ is operationally monotone at every owner and a \textnormal{\nfixed{}} run returns $s$, every solved owner $x$, including non-roots, has a final-state replay, and every such replay satisfies
\[
 T(x)\Downarrow_s o\quad\Longrightarrow\quad
 \sigma_s(x)\,\narrow\,(\mathit{direct}(o)\sqcup\mathit{side}_{c_s}(x))
 \simeq\sigma_s(x).
\]
\end{theorem}

Together with sufficient fuel, this gives a terminating, correct, narrowing-fixed result on finite supported systems, including at solved non-roots.
The public Rocq theorem for \nfixed{} is \solverSource{narrowing_fixed_point/Precision.v}{1543}{\texttt{successful\_run\_fixed}}.

\paragraph{Fallback avoidance on non-side-effecting systems.}
For finite supported, operationally monotone systems without side effects, every successful Restarting run already avoids fallback to \textsf{Widen} (\solverSource{restarting/Theorems.v}{193}{\texttt{ordinary\_avoids\_fallback}}).
The missing component for narrowing fixpoint, in that case, is to add controlled owners to the queue on change.
Then, every solved unknown has a final-state replay, and every such replay satisfies $\sigma_s(x)\,\narrow\,\mathit{direct}(o)\simeq\sigma_s(x)$.
The public theorem for \solvervariant{R*} is \solverSource{restarting/Theorems.v}{196}{\texttt{successful\_run\_fixed}}.

\vspace{1em}
In the introduction, we stated (R2), that a solver's public contract should distinguish termination and correctness from precision guarantees and state the assumptions for each.
All \slrtc{} solvers are totally correct given finite support (only finitely many unknowns are discovered), well-founded strategy trees (right-hand sides terminate), and the update policy laws. Note \sourceAt{rocq/common/BoxUpdate.v}{47}{\texttt{OneBoxUpdate}} is a valid update policy when given a valid widening and narrowing operator.
Leastness additionally requires operational monotonicity (right-hand sides are monotonic on values and dependencies) and source structness (bottom unknowns may not produce non-bottom (side-)effects). The result indicates that the only source of precision loss is the update operator (given monotonicity and source strictness).
Narrowing fixedness additionally requires operational monotonicity and requeue of controlled owners on change.

%% file: extraction.tex
\section{Executability and Extraction}
\label{sec:extraction}

For each solver available in the \sourceLink{}{repository}, the formal proofs cover its pure small-step execution.
Rocq extraction into OCaml removes laws and proof terms while retaining solver state, queues, the transfer-tree evaluator, and calls to computational client operations.
The Simple, Restarting, and Narrowing Fixed Point machines extract to OCaml.
The extraction directives are in \sourceDir{rocq/extraction/}, and the generated libraries are in \sourceDir{ocaml/}.
Strategy tree based version list-based data-structures meant for testing are in \sourceDir{ocaml/extracted}.
The optimized callback library is in
\sourceDir{ocaml/library} and the specialized Goblint version in \sourceDir{ocaml/adapters/goblint}.
This covers the requirement (R3) for mechanized extraction from proven sources.

We will use the static analysis framework Goblint to evaluate the solvers. 
Goblint uses OCaml callbacks rather than strategy trees.
The adapters implement the state with mutable data structures and use extracted control functions.
Appendix~\ref{sec:adapter-assumptions} states the client laws and implementation assumptions needed at this boundary.

%% file: evaluation.tex
\input{generated/evaluation-facts}
\section{Performance Evaluation}
\label{sec:evaluation}

We compare the six \slrtc{} solvers with Goblint's \texttt{td3} ($\mathrm{TD}_\textrm{side}$ by Seidl and Vogler \cite{SeidlVogler2021}) and \texttt{slr3} (\textrm{SLR$^+$} by Apinis et al. \cite{ApinisSeidlVojdani2013}).
For the evaluation we selected the \texttt{no-data-race} category of SV-COMP 2026~\cite{beyer2026evaluating}---which is near the original target of the Goblint analyzer~\cite{Seidl03,VojdaniVene09}.
We use Goblint's SV-COMP 2026 portfolio \cite{saan2026goblint} configurations.
The four Restarting variants disable controlled-owner requeue, while \nfixed{} enable requeue, following their respective defaults.
For that category, the official competition results show that Goblint (with \texttt{td3}) gave the correct result on 713 tasks out of 1030 tasks with running times ranging from 0.13 to 2.8 seconds.
Here, we compare running times on tasks with matching completed outcomes and examine outcome differences on the remaining tasks.
The accompanying artifact~\cite{SLRTCArtifact} provides the environment, scripts, and recorded measurements for reproducing the proof checks and benchmarks.

The measurements were run in an x86-64 Linux container on an AMD EPYC 7742 processor, with 16 exposed CPU cores and 31.3\,GiB of RAM.
Tasks are run sequentially with one CPU core, \EvalMemoryGB\,GB of memory, and a \EvalLimit{}-second CPU-time limit.
We record CPU time for the complete portfolio invocation, including any successive analysis configurations, but excluding witness generation.
From these results, we form an agreement group of \EvalMatchingTasks{} tasks with matching completed outcomes across all eight solvers and a remaining group of \EvalOtherTasks{} tasks.
Identical failures do not qualify as agreement.
Appendix~\ref{sec:evaluation-appendix} reports proof-checking costs.
\begin{table}[btp]
  \centering
  \caption{Results for the two task groups, with a \EvalLimit{}-second CPU limit for both.
  In the agreement group, each solver returns \EvalCorrect{} correct verdicts and \EvalUnknown{} \texttt{unknown}; the column reports total CPU time.
  The remaining columns count outcomes on the second group.
  A timeout annotated with an exception is counted once as a timeout.}
  \label{tab:solver-results}
  \input{generated/solver-results-table}
\end{table}

On the agreement group, every solver produces \EvalCorrect{} correct (as defined by the task) verdicts and \EvalUnknown{} \texttt{unknown}, without timeouts or exceptions.
The agreement column of Table~\ref{tab:solver-results} sums CPU time over all \EvalMatchingTasks{} tasks, including the shared \texttt{unknown} results.
The totals range from \EvalTotalMin{} to \EvalTotalMax{} seconds.
Simple and the four Restarting variants have total CPU times between the two baselines.
The \nfixed{} solver takes \EvalNvsSLR\% more CPU time than \texttt{slr3} on this group.

\begin{figure}[tbp]
  \centering
  \input{generated/solver-timing-quantiles}
  \caption{Per-task CPU-time ratios on the \EvalMatchingTasks{} tasks in the agreement group of Table~\ref{tab:solver-results}.
  Dots show medians, thick segments the 25th--75th percentiles, thin segments the 5th--95th percentiles, and diamonds the extrema.
  Both panels use the same logarithmic scale, with $1\times$ denoting equal CPU time and no observations omitted.}
  \label{fig:solver-ratios}
\end{figure}
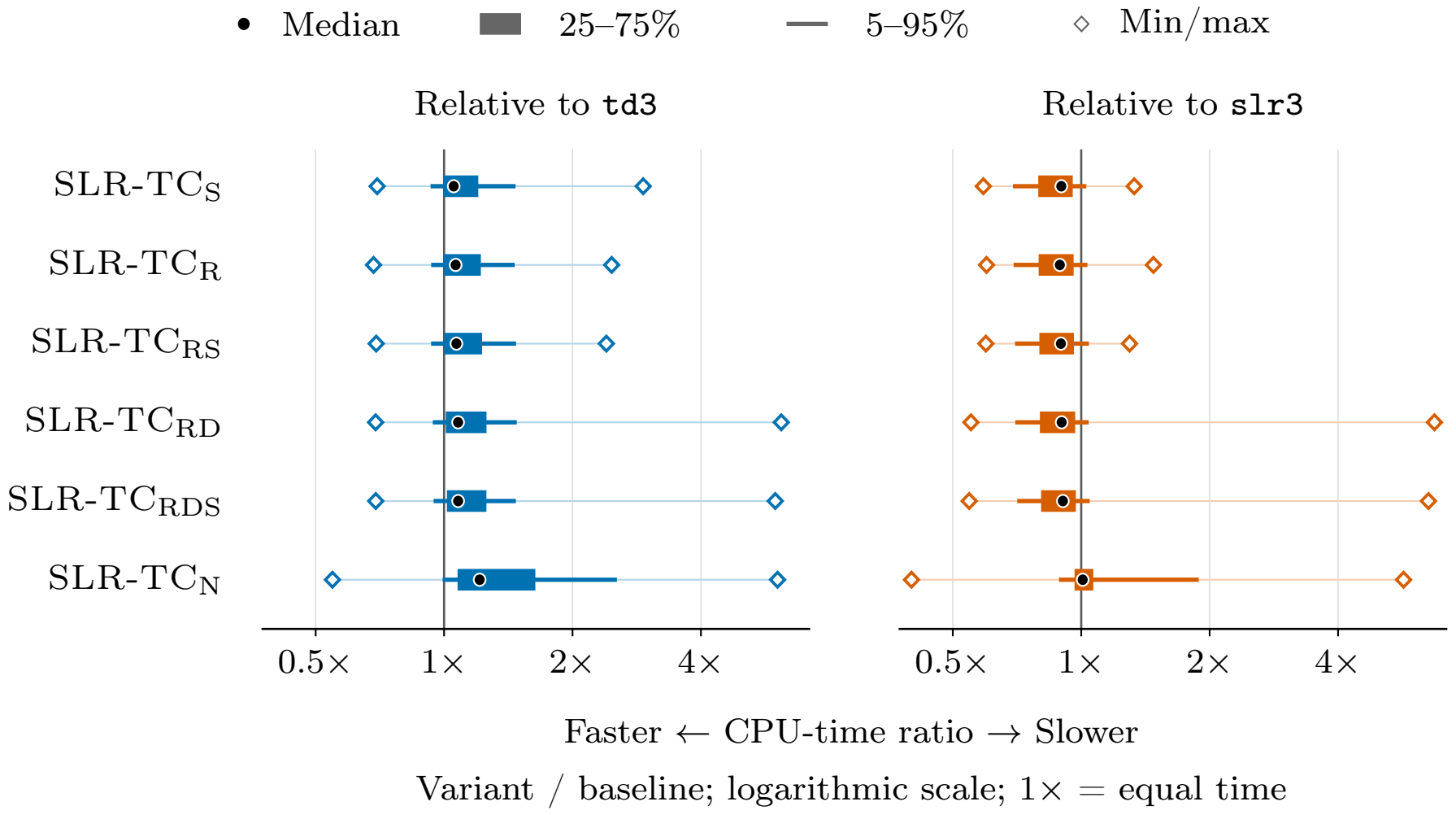

Figure~\ref{fig:solver-ratios} shows how the timing differences to \texttt{td3} and \texttt{slr3} vary across tasks.
For each task, we compute the ratio $t/t_b$, where $t$ is the variant's CPU time and $t_b$ is the baseline solvers CPU time on the same task; ratios below one favor the variant.
The median ratios relative to \texttt{td3} range from $\EvalTDMedianMin$ to $\EvalTDMedianMax$, while those relative to \texttt{slr3} range from $\EvalSLRMedianMin$ to $\EvalSLRMedianMax$.
The quantile intervals and extrema also show that similar totals can coexist with larger differences on individual tasks.
These quantiles weight each task equally, whereas the totals give longer tasks more weight.

%% file: generated/evaluation-facts.tex
\newcommand{\EvalTotalTasks}{1030}
\newcommand{\EvalPopulation}{1030}
\newcommand{\EvalMatchingTasks}{828}
\newcommand{\EvalOtherTasks}{202}
\newcommand{\EvalCorrect}{713}
\newcommand{\EvalUnknown}{115}
\newcommand{\EvalTotalMin}{399.72}
\newcommand{\EvalTotalMax}{623.79}
\newcommand{\EvalTDMedianMin}{1.05}
\newcommand{\EvalTDMedianMax}{1.21}
\newcommand{\EvalSLRMedianMin}{0.89}
\newcommand{\EvalSLRMedianMax}{1.01}
\newcommand{\EvalMemoryGB}{2}
\newcommand{\EvalLimit}{10}
\newcommand{\EvalElapsedMinutes}{318.4}
\newcommand{\EvalNvsTD}{56.1}
\newcommand{\EvalNvsSLR}{10.0}

%% file: generated/solver-results-table.tex
\begingroup
\small
\setlength{\tabcolsep}{3pt}
\begin{tabular}{@{}l S[table-format=3.2] S[table-format=1.0] S[table-format=2.0] S[table-format=3.0] S[table-format=1.0] S[table-format=1.0]@{}}
\toprule
 & {\shortstack{Agreement\\(828 tasks)}} & \multicolumn{5}{c}{\shortstack{Remaining group\\(202 tasks)}} \\
\cmidrule(lr){2-2}\cmidrule(l){3-7}
Solver & {CPU time (s)} & {Correct} & {Unknown} & {Timeout} & {Exception} & {Memory} \\
\midrule
\texttt{td3} & 399.72 & 1 & 67 & 123 & 7 & 4 \\
\texttt{slr3} & 567.02 & 1 & 3 & 187 & 7 & 4 \\
\simple & 492.19 & 1 & 61 & 129 & 7 & 4 \\
\rbase & 471.99 & 1 & 65 & 125 & 7 & 4 \\
\rside & 474.04 & 1 & 65 & 125 & 7 & 4 \\
\rdead & 490.63 & 0 & 64 & 125 & 9 & 4 \\
\rfull & 490.21 & 0 & 64 & 125 & 9 & 4 \\
\nfixed & 623.79 & 0 & 59 & 131 & 8 & 4 \\
\bottomrule
\end{tabular}
\endgroup

%% file: generated/solver-timing-quantiles.tex
\begin{tikzpicture}[x=0.96cm,y=1cm,font=\fontsize{8}{9}\selectfont]
\definecolor{tdblue}{HTML}{0072B2}
\definecolor{slrorange}{HTML}{D55E00}
\draw[black!20,line width=0.2pt] (2.1089,1.4000) -- (2.1089,5.3000);
\draw[black,line width=0.4pt] (2.1089,1.4000) -- (2.1089,1.3400);
\node[] at (2.1089,1.1200) {$0.5\times$};
\draw[black!20,line width=0.2pt] (3.1974,1.4000) -- (3.1974,5.3000);
\draw[black,line width=0.4pt] (3.1974,1.4000) -- (3.1974,1.3400);
\node[] at (3.1974,1.1200) {$1\times$};
\draw[black!20,line width=0.2pt] (4.2859,1.4000) -- (4.2859,5.3000);
\draw[black,line width=0.4pt] (4.2859,1.4000) -- (4.2859,1.3400);
\node[] at (4.2859,1.1200) {$2\times$};
\draw[black!20,line width=0.2pt] (5.3743,1.4000) -- (5.3743,5.3000);
\draw[black,line width=0.4pt] (5.3743,1.4000) -- (5.3743,1.3400);
\node[] at (5.3743,1.1200) {$4\times$};
\draw[black!65,line width=0.5pt] (3.1974,1.4000) -- (3.1974,5.3000);
\draw[black,line width=0.5pt] (1.6500,1.4000) -- (6.3000,1.4000);
\node[] at (3.9750,5.6800) {Relative to \texttt{td3}};
\draw[tdblue!30,line width=0.4pt] (2.6301,5.0000) -- (4.8851,5.0000);
\draw[tdblue,line width=1pt] (3.0828,5.0000) -- (3.8028,5.0000);
\draw[tdblue,line width=5pt] (3.1907,5.0000) -- (3.4874,5.0000);
\draw[tdblue,fill=white,line width=0.7pt] (2.6301,5.0600) -- (2.6901,5.0000) -- (2.6301,4.9400) -- (2.5701,5.0000) -- cycle;
\draw[tdblue,fill=white,line width=0.7pt] (4.8851,5.0600) -- (4.9451,5.0000) -- (4.8851,4.9400) -- (4.8251,5.0000) -- cycle;
\draw[white,fill=black,line width=0.4pt] (3.2786,5.0000) circle (0.05);
\node[anchor=east] at (1.4500,5.0000) {\simple};
\draw[tdblue!30,line width=0.4pt] (2.5995,4.3600) -- (4.6178,4.3600);
\draw[tdblue,line width=1pt] (3.0882,4.3600) -- (3.7959,4.3600);
\draw[tdblue,line width=5pt] (3.1974,4.3600) -- (3.5091,4.3600);
\draw[tdblue,fill=white,line width=0.7pt] (2.5995,4.4200) -- (2.6595,4.3600) -- (2.5995,4.3000) -- (2.5395,4.3600) -- cycle;
\draw[tdblue,fill=white,line width=0.7pt] (4.6178,4.4200) -- (4.6778,4.3600) -- (4.6178,4.3000) -- (4.5578,4.3600) -- cycle;
\draw[white,fill=black,line width=0.4pt] (3.2953,4.3600) circle (0.05);
\node[anchor=east] at (1.4500,4.3600) {\rbase};
\draw[tdblue!30,line width=0.4pt] (2.6221,3.7200) -- (4.5726,3.7200);
\draw[tdblue,line width=1pt] (3.0873,3.7200) -- (3.8075,3.7200);
\draw[tdblue,line width=5pt] (3.1987,3.7200) -- (3.5196,3.7200);
\draw[tdblue,fill=white,line width=0.7pt] (2.6221,3.7800) -- (2.6821,3.7200) -- (2.6221,3.6600) -- (2.5621,3.7200) -- cycle;
\draw[tdblue,fill=white,line width=0.7pt] (4.5726,3.7800) -- (4.6326,3.7200) -- (4.5726,3.6600) -- (4.5126,3.7200) -- cycle;
\draw[white,fill=black,line width=0.4pt] (3.3020,3.7200) circle (0.05);
\node[anchor=east] at (1.4500,3.7200) {\rside};
\draw[tdblue!30,line width=0.4pt] (2.6172,3.0800) -- (6.0552,3.0800);
\draw[tdblue,line width=1pt] (3.1015,3.0800) -- (3.8134,3.0800);
\draw[tdblue,line width=5pt] (3.2119,3.0800) -- (3.5569,3.0800);
\draw[tdblue,fill=white,line width=0.7pt] (2.6172,3.1400) -- (2.6772,3.0800) -- (2.6172,3.0200) -- (2.5572,3.0800) -- cycle;
\draw[tdblue,fill=white,line width=0.7pt] (6.0552,3.1400) -- (6.1152,3.0800) -- (6.0552,3.0200) -- (5.9952,3.0800) -- cycle;
\draw[white,fill=black,line width=0.4pt] (3.3162,3.0800) circle (0.05);
\node[anchor=east] at (1.4500,3.0800) {\rdead};
\draw[tdblue!30,line width=0.4pt] (2.6183,2.4400) -- (6.0042,2.4400);
\draw[tdblue,line width=1pt] (3.1088,2.4400) -- (3.8052,2.4400);
\draw[tdblue,line width=5pt] (3.2215,2.4400) -- (3.5562,2.4400);
\draw[tdblue,fill=white,line width=0.7pt] (2.6183,2.5000) -- (2.6783,2.4400) -- (2.6183,2.3800) -- (2.5583,2.4400) -- cycle;
\draw[tdblue,fill=white,line width=0.7pt] (6.0042,2.5000) -- (6.0642,2.4400) -- (6.0042,2.3800) -- (5.9442,2.4400) -- cycle;
\draw[white,fill=black,line width=0.4pt] (3.3165,2.4400) circle (0.05);
\node[anchor=east] at (1.4500,2.4400) {\rfull};
\draw[tdblue!30,line width=0.4pt] (2.2512,1.8000) -- (6.0237,1.8000);
\draw[tdblue,line width=1pt] (3.1848,1.8000) -- (4.6623,1.8000);
\draw[tdblue,line width=5pt] (3.3119,1.8000) -- (3.9709,1.8000);
\draw[tdblue,fill=white,line width=0.7pt] (2.2512,1.8600) -- (2.3112,1.8000) -- (2.2512,1.7400) -- (2.1912,1.8000) -- cycle;
\draw[tdblue,fill=white,line width=0.7pt] (6.0237,1.8600) -- (6.0837,1.8000) -- (6.0237,1.7400) -- (5.9637,1.8000) -- cycle;
\draw[white,fill=black,line width=0.4pt] (3.4988,1.8000) circle (0.05);
\node[anchor=east] at (1.4500,1.8000) {\nfixed};
\draw[black!20,line width=0.2pt] (7.5089,1.4000) -- (7.5089,5.3000);
\draw[black,line width=0.4pt] (7.5089,1.4000) -- (7.5089,1.3400);
\node[] at (7.5089,1.1200) {$0.5\times$};
\draw[black!20,line width=0.2pt] (8.5974,1.4000) -- (8.5974,5.3000);
\draw[black,line width=0.4pt] (8.5974,1.4000) -- (8.5974,1.3400);
\node[] at (8.5974,1.1200) {$1\times$};
\draw[black!20,line width=0.2pt] (9.6859,1.4000) -- (9.6859,5.3000);
\draw[black,line width=0.4pt] (9.6859,1.4000) -- (9.6859,1.3400);
\node[] at (9.6859,1.1200) {$2\times$};
\draw[black!20,line width=0.2pt] (10.7743,1.4000) -- (10.7743,5.3000);
\draw[black,line width=0.4pt] (10.7743,1.4000) -- (10.7743,1.3400);
\node[] at (10.7743,1.1200) {$4\times$};
\draw[black!65,line width=0.5pt] (8.5974,1.4000) -- (8.5974,5.3000);
\draw[black,line width=0.5pt] (7.0500,1.4000) -- (11.7000,1.4000);
\node[] at (9.3750,5.6800) {Relative to \texttt{slr3}};
\draw[slrorange!30,line width=0.4pt] (7.7677,5.0000) -- (9.0463,5.0000);
\draw[slrorange,line width=1pt] (8.0190,5.0000) -- (8.6403,5.0000);
\draw[slrorange,line width=5pt] (8.2334,5.0000) -- (8.5254,5.0000);
\draw[slrorange,fill=white,line width=0.7pt] (7.7677,5.0600) -- (7.8277,5.0000) -- (7.7677,4.9400) -- (7.7077,5.0000) -- cycle;
\draw[slrorange,fill=white,line width=0.7pt] (9.0463,5.0600) -- (9.1063,5.0000) -- (9.0463,4.9400) -- (8.9863,5.0000) -- cycle;
\draw[white,fill=black,line width=0.4pt] (8.4285,5.0000) circle (0.05);
\draw[slrorange!30,line width=0.4pt] (7.7949,4.3600) -- (9.2093,4.3600);
\draw[slrorange,line width=1pt] (8.0246,4.3600) -- (8.6497,4.3600);
\draw[slrorange,line width=5pt] (8.2364,4.3600) -- (8.5328,4.3600);
\draw[slrorange,fill=white,line width=0.7pt] (7.7949,4.4200) -- (7.8549,4.3600) -- (7.7949,4.3000) -- (7.7349,4.3600) -- cycle;
\draw[slrorange,fill=white,line width=0.7pt] (9.2093,4.4200) -- (9.2693,4.3600) -- (9.2093,4.3000) -- (9.1493,4.3600) -- cycle;
\draw[white,fill=black,line width=0.4pt] (8.4161,4.3600) circle (0.05);
\draw[slrorange!30,line width=0.4pt] (7.7892,3.7200) -- (9.0071,3.7200);
\draw[slrorange,line width=1pt] (8.0363,3.7200) -- (8.6624,3.7200);
\draw[slrorange,line width=5pt] (8.2428,3.7200) -- (8.5358,3.7200);
\draw[slrorange,fill=white,line width=0.7pt] (7.7892,3.7800) -- (7.8492,3.7200) -- (7.7892,3.6600) -- (7.7292,3.7200) -- cycle;
\draw[slrorange,fill=white,line width=0.7pt] (9.0071,3.7800) -- (9.0671,3.7200) -- (9.0071,3.6600) -- (8.9471,3.7200) -- cycle;
\draw[white,fill=black,line width=0.4pt] (8.4252,3.7200) circle (0.05);
\draw[slrorange!30,line width=0.4pt] (7.6627,3.0800) -- (11.5912,3.0800);
\draw[slrorange,line width=1pt] (8.0388,3.0800) -- (8.6605,3.0800);
\draw[slrorange,line width=5pt] (8.2471,3.0800) -- (8.5464,3.0800);
\draw[slrorange,fill=white,line width=0.7pt] (7.6627,3.1400) -- (7.7227,3.0800) -- (7.6627,3.0200) -- (7.6027,3.0800) -- cycle;
\draw[slrorange,fill=white,line width=0.7pt] (11.5912,3.1400) -- (11.6512,3.0800) -- (11.5912,3.0200) -- (11.5312,3.0800) -- cycle;
\draw[white,fill=black,line width=0.4pt] (8.4318,3.0800) circle (0.05);
\draw[slrorange!30,line width=0.4pt] (7.6480,2.4400) -- (11.5402,2.4400);
\draw[slrorange,line width=1pt] (8.0551,2.4400) -- (8.6693,2.4400);
\draw[slrorange,line width=5pt] (8.2573,2.4400) -- (8.5519,2.4400);
\draw[slrorange,fill=white,line width=0.7pt] (7.6480,2.5000) -- (7.7080,2.4400) -- (7.6480,2.3800) -- (7.5880,2.4400) -- cycle;
\draw[slrorange,fill=white,line width=0.7pt] (11.5402,2.5000) -- (11.6002,2.4400) -- (11.5402,2.3800) -- (11.4802,2.4400) -- cycle;
\draw[white,fill=black,line width=0.4pt] (8.4419,2.4400) circle (0.05);
\draw[slrorange!30,line width=0.4pt] (7.1588,1.8000) -- (11.3294,1.8000);
\draw[slrorange,line width=1pt] (8.4086,1.8000) -- (9.5935,1.8000);
\draw[slrorange,line width=5pt] (8.5409,1.8000) -- (8.6997,1.8000);
\draw[slrorange,fill=white,line width=0.7pt] (7.1588,1.8600) -- (7.2188,1.8000) -- (7.1588,1.7400) -- (7.0988,1.8000) -- cycle;
\draw[slrorange,fill=white,line width=0.7pt] (11.3294,1.8600) -- (11.3894,1.8000) -- (11.3294,1.7400) -- (11.2694,1.8000) -- cycle;
\draw[white,fill=black,line width=0.4pt] (8.6099,1.8000) circle (0.05);
\fill (1.5,6.32) circle (0.05);
\node[anchor=west] at (1.7000,6.3200) {Median};
\draw[black!60,line width=5pt] (3.5000,6.3200) -- (3.8500,6.3200);
\node[anchor=west] at (4.0500,6.3200) {25--75\%};
\draw[black!60,line width=1pt] (6.1000,6.3200) -- (6.4500,6.3200);
\node[anchor=west] at (6.6500,6.3200) {5--95\%};
\draw[black!60,fill=white] (8.6,6.38) -- (8.66,6.32) -- (8.6,6.26) -- (8.54,6.32) -- cycle;
\node[anchor=west] at (8.8000,6.3200) {Min/max};
\node[] at (6.6500,0.5700) {Faster $\leftarrow$ CPU-time ratio $\rightarrow$ Slower};
\node[] at (6.6500,0.0800) {Variant / baseline; logarithmic scale; $1\times$ = equal time};
\end{tikzpicture}

%% file: related-work.tex
\section{Related Work}
\label{sec:related-work}

\subsection{Local fixed-point computation}

Classical dataflow solvers propagate values over a graph known in advance~\cite{Kildall1973}; weak topological orderings additionally organize widening around its strongly connected components~\cite{Bourdoncle1993}.
\slrtc{} instead belongs to the local generic tradition: right-hand sides are executed as black boxes, and both relevant unknowns and dependencies are discovered from a query.
Early accounts include Andersen's local computation of simultaneous fixed points~\cite{Andersen1992} and Le Charlier and Van Hentenryck's universal top-down algorithm~\cite{LeCharlierVanHentenryck1992}.
Fecht and Seidl's local generic solver computes partial approximate solutions without requiring monotonicity and returns the least solution under a weak monotonicity condition~\cite{FechtSeidl1999}.
The later top-down solver line develops dynamic dependency tracking, stabilization, and practical iteration strategies~\cite{SeidlVogler2021}.
Strategy trees make these black-box evaluations accessible to verification: they expose the sequence of queries and the dependence of later queries on earlier answers without giving the right-hand side access to the solver's internal state~\cite{hofmann2010pure}.
Our transfer trees cover the interaction model with side contributions and explicit demands~\cite{TilscherGrassSeidl2026,kocal2026same}.

Abstract dependency graphs generalize Boolean dependency graphs to Noetherian partial orders and provide an implemented local algorithm for the minimum fixed-point value of a queried vertex~\cite{EnevoldsenLarsenSrba2019}.
Their dependencies form a finite explicit hypergraph with monotone labels.
\slrtc{} instead discovers dependencies while executing higher-order transfer trees and admits semantic side effects.

\subsection{Side effects, widening, and narrowing}

Side-effecting constraint systems represent analyses that combine flow-sensitive local information with flow-insensitive global invariants~\cite{ApinisSeidlVojdani2012}.
This representation underlies Goblint's thread-modular analyses~\cite{VojdaniEtAl2016,SaanEtAl2021}.
For the digest framework, Schwarz and Erhard instead present an equivalent expansion into explicit constraints, treating the more general side-effecting formulation with dynamically discovered dependencies as orthogonal to digests~\cite{SchwarzErhard2024}.

Widening and narrowing make termination and precision depend on the iteration strategy.
Interleaving them can recover precision before coarse values propagate to other unknowns, while restricting them to selected points avoids unnecessary approximation~\cite{AmatoEtAl2016,SeidlVogler2021}.
Apinis, Seidl, and Vojdani study their combination for non-monotone systems and the dynamic selection of update points in top-down solving~\cite{ApinisSeidlVojdani2013,ApinisSeidlVojdani2016}.
Amato et al. introduce the combined warrowing operator and adapt global, worklist, local, restarting, and side-effecting solvers; for monotone systems their local variants terminate when only finitely many unknowns are encountered~\cite{AmatoEtAl2016}.
\slrtc{} sits in the same algorithmic setting, with explicit finite-support and update-progress contracts.

Stemmler et al. propose three precision improvements for origin-indexed global contributions~\cite{StemmlerEtAl2025}: per-origin narrowing, reluctant widening, and removal of obsolete contributions.
\slrtc{} maintains per-source cells.
The \solvervariant{RD*}{} and \nfixed{} solvers supply bottom as the update input for obsolete contributions.
This leaves reluctant widening as a missing feature in \slrtc{}.

\subsection{Mechanized solver verification}

Hofmann, Karbyshev, and Seidl verify the local generic solver RLD in Coq~\cite{HofmannKarbyshevSeidl2010}.
Their development proves partial correctness for pure strategy-tree equations conditional on a run; the generic recursion is represented by inductive function graphs, and no termination or extraction result is reported.

De Vilhena, Pottier, and Jourdan instead verify a concurrent imperative HeapLang implementation in Iris and relate returning queries to an optimal partial least-fixed-point specification~\cite{deVilhenaPottierJourdan2020}.
Its public equations are pure, its solver uses neither widening nor narrowing.

Stade, Tilscher, and Seidl verify partial correctness of the pure top-down solver in Isabelle/HOL by relating its dependency and destabilization machinery to a simpler solver~\cite{StadeTilscherSeidl2024,StadeTilscherSeidlAFP2024}.
The development supplies executable code equations, but proves equivalence of termination behavior rather than termination.

Tilscher, Gra{\ss}, and Seidl verify a side-effecting extension with a generic global update-rule interface~\cite{TilscherGrassSeidl2026}.
Conditional on termination, every sound update rule yields a partial post-solution; precise join accumulation and additional monotonicity assumptions yield the least partial post-solution.
Their artifact verifies concrete update rules, but does not prove termination of the solver.

Tilscher, Gra{\ss}, Seidl, and Stade continue their line to a warrowing solver and a solver with per-unknown widening and narrowing phases~\cite{TilscherGrassSeidlStade2026}.
They prove the former partially correct whenever it terminates, and the latter terminating for finite sets of unknowns, without monotonicity for either result.
With monotone right-hand sides and dependencies, and widening that leaves an unknown unchanged whenever its new input is smaller, the solvers perform the same computations, which yields total correctness of both.
Their counterexamples distinguish monotonicity of returned values from monotonicity of the set of unknowns read: decreasing an input can expose a previously unseen dependency even when the right-hand side remains monotone.
This can trigger increasing work during narrowing and invalidate the post-solution argument.
Their dependency condition prevents such new reads under decreasing valuations; our operational conditions in Section~\ref{sec:monotonicity} compare evaluation observations and also account for side contributions and explicit demands.
Their formal algorithms cover the pure local core of Goblint's \texttt{td3}; the total-correctness result does not cover its semantic side effects or establish leastness.

La Spina, Demange, and Blazy verify iterative and recursive weak-topological-ordering (WTO) dataflow solvers in Coq, extract them to OCaml, integrate them with CompCert, and evaluate them on forward and backward analyses~\cite{LaSpinaDemangeBlazy2025}.
This is the closest comparison for extraction and evaluation, but its solvers operate over a fixed control-flow graph, use fuel without proving a sufficient bound, and have no semantic side effects.
Translation validation of an unverified iterator, as used in verified C value analysis~\cite{BlazyEtAl2013}, marks a different trust boundary from verifying the solver implementation itself.
Checking the returned invariants establishes their validity independently of the iteration strategy, but does not establish that the iterator will return.

\subsection{Positioning}

\slrtc{} establishes total correctness for local solving with dynamically discovered dependencies and source-indexed semantic side effects.
Under finite support and explicit bounds on changing updates, every solver terminates with a correct result, and sufficient fuel exists for its executable version.
These update requirements are stronger than in the TD development in Isabelle.
They allow our total-correctness proof to dispense with monotonicity of the constraint system, which is required by the equivalence-based argument for the top-down solvers.

Our precision guarantees require additional assumptions.
Operational monotonicity, upper-bound-preserving updates, and source strictness outside the roots yield leastness of the returned store extended with bottom.
For \nfixed{}, operational monotonicity and the widening/narrowing laws of Section~\ref{sec:n-fixed-result} yield a narrowing fixpoint at every solved unknown.
%

%% file: conclusion.tex
\section{Conclusion}

\slrtc{} provides six local-solver family members through three executable Rocq algorithms: Simple, feature-parameterized Restarting, and Narrowing Fixed Point.
Under finite support and the stated laws for client operations, every solver terminates, has sufficient executable fuel, and returns correct results for the requested roots.
With upper-bound-preserving updates, operational monotonicity, and source strictness outside the initial roots, the returned store's bottom completion is a least solution on the finite support.
Under the stated widening/narrowing and operational monotonicity laws, \nfixed{} returns a narrowing fixpoint at every solved unknown, including those discovered while answering the initial queries.
The full executable solvers extract to OCaml.

%% file: evaluation-appendix.tex
\input{generated/artifact-facts}
\section{Proof-Checking Cost and Extended Benchmark Evaluation}
\label{sec:evaluation-appendix}

The accompanying artifact supplies the build environment and scripts for rerunning the proof checks and benchmarks.
Its reporting scripts generate the tables and figures directly from recorded measurements as LaTeX fragments, which are included in the paper and also compile separately to PDF.

The artifact also supports parallel benchmark execution with a command line flag. 
BenchExec can run multiple tasks within each solver run concurrently, retaining the per-task CPU and memory limits.
However, the tables and figures in this paper use sequential measurements.

\subsection{Proof-checking cost}
\input{generated/proof-check-facts}
A fresh offline check of the \ProofFiles{} Rocq units and subsequent OCaml and adapter checks takes \ProofMinutes{} minutes in a Linux/\texttt{\ProofArchitecture} Docker container on an \ProofMachine{} with \ProofGuestGiB{}\,GiB guest RAM.
All proofs undergo ordinary \texttt{.vo} compilation; container memory peaks at \ProofContainerGiB{}\,GiB, including file cache.
Table~\ref{tab:proof-check} groups compilation units by solver. 
Restarting's four variants share one proof.
Concrete instance audits are included in the corresponding solver rows; the validation row contains Restarting's auxiliary narrowing lemma.

\begin{table}[!htbp]
  \centering
  \caption{Cost of a fresh proof, extraction, and adapter check. Time is summed per-file elapsed time. Lines count Rocq source, including comments and blank lines. Shared files are counted once. Peak RSS is the largest process high-water mark.}
  \label{tab:proof-check}
  {\small\input{generated/proof-check-table}}
\end{table}

\subsection{The 100-task subset and the full category}

The smaller benchmark run takes the first \ArtifactTasks{} tasks ordered by the SHA-256 hash of a fixed seed and task path.
It uses the same tool build and limits as the full \FullTasks{}-task evaluation in Section~\ref{sec:evaluation}.
Elapsed time was \ArtifactMinutes{} minutes, compared with \FullMinutes{} minutes for the full run.

Table~\ref{tab:artifact-comparison} compares the separately measured runs.
Correct-verdict rates are \ArtifactCorrectPercentMin\% in the subset and \FullCorrectPercentMin--\FullCorrectPercentMax\% in the full run; agreement rates are \ArtifactAgreementPercent\% and \FullAgreementPercent\%, respectively.
Across the shared tasks and all eight solvers, \RepeatedOutcomeChanges{} outcomes change between runs.
Simple and the four Restarting variants have total CPU times between the baselines in both runs.
The \nfixed{} solver takes \ArtifactNOverSLR{} times the CPU time of \texttt{slr3} on the subset's agreement group and \FullNOverSLR{} times on the full run's agreement group.
The subset misses the memory failures and some exceptions of the full category.

\begin{table}[htbp]
  \centering
  \caption{All-task outcome counts and CPU-time ratios on each run's independently formed agreement group, relative to \texttt{td3}.
  Timeouts include exception-annotated timeouts; neither run contains incorrect verdicts.}
  \label{tab:artifact-comparison}
  \input{generated/artifact-comparison-table}
\end{table}
\FloatBarrier

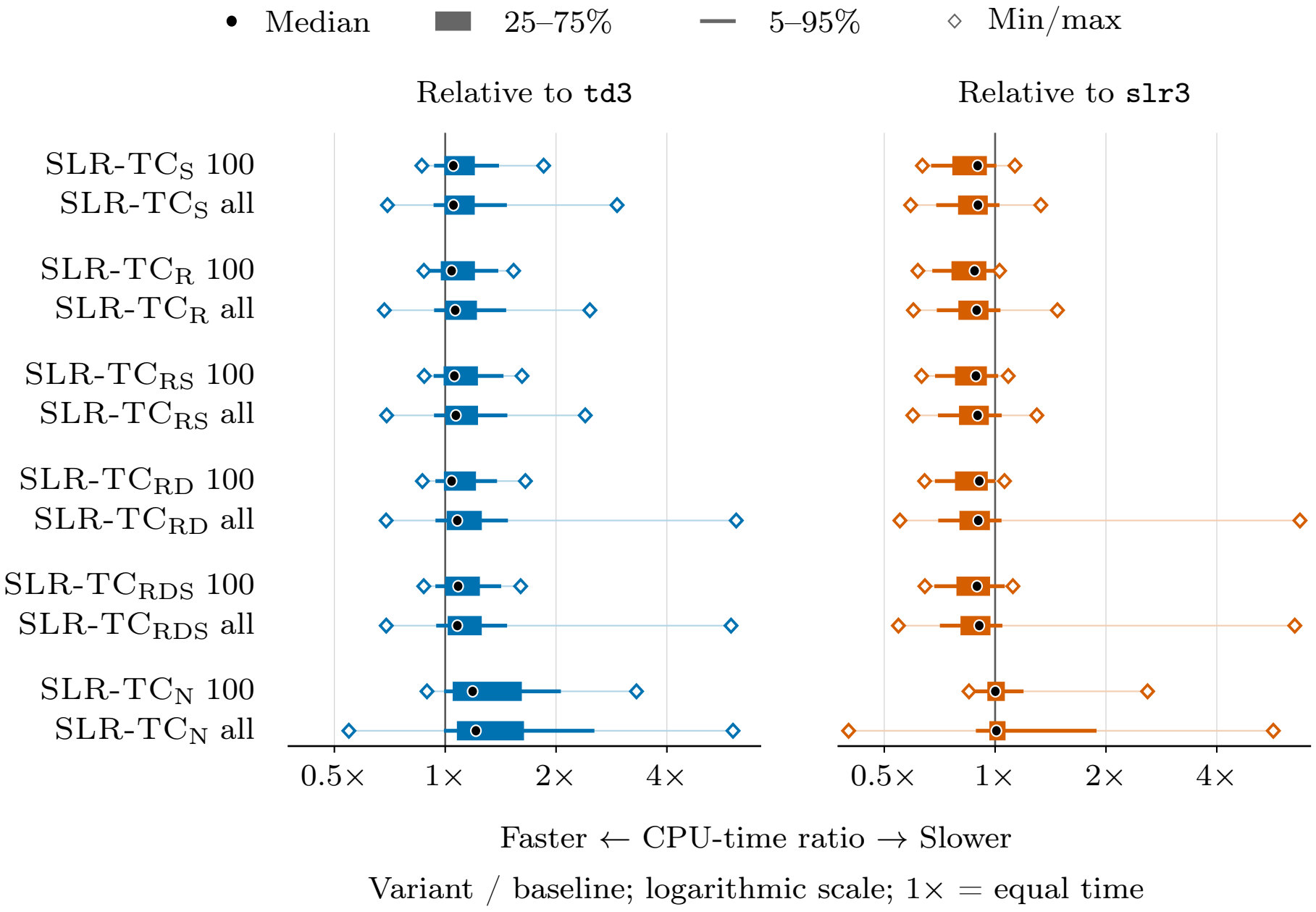
\begin{figure}[htbp]
  \centering
  \input{generated/artifact-timing-quantiles}
  \caption{Per-task CPU-time ratio quantiles for the \ArtifactTasks{}-task subset (rows marked 100; \ArtifactAgreement{} agreement tasks) and the full \FullTasks{}-task run (rows marked all; \FullAgreement{} agreement tasks).
  Dots show medians, thick segments the 25th--75th percentiles, thin segments the 5th--95th percentiles, and diamonds the extrema.
  Both panels and both runs share a logarithmic scale; ratios below one favor the variant.}
  \label{fig:subset-ratios}
\end{figure}

Figure~\ref{fig:subset-ratios} compares the per-task timing-ratio distributions in the same style as Figure~\ref{fig:solver-ratios}.
Each run uses its own agreement group, so the comparison shows how the distributions change when moving from the subset to the full category.
The two runs use a common scale; the extrema include every task in the respective agreement group.
Figure~\ref{fig:correct-quantiles} shows CPU-time quantiles for correct results, following the SV-COMP plotting style~\cite{beyer2013second,beyer2019reliable}.

\clearpage
\begin{landscape}
\thispagestyle{plain}
\begin{figure}[p]
  \centering
  \resizebox{0.97\linewidth}{!}{\input{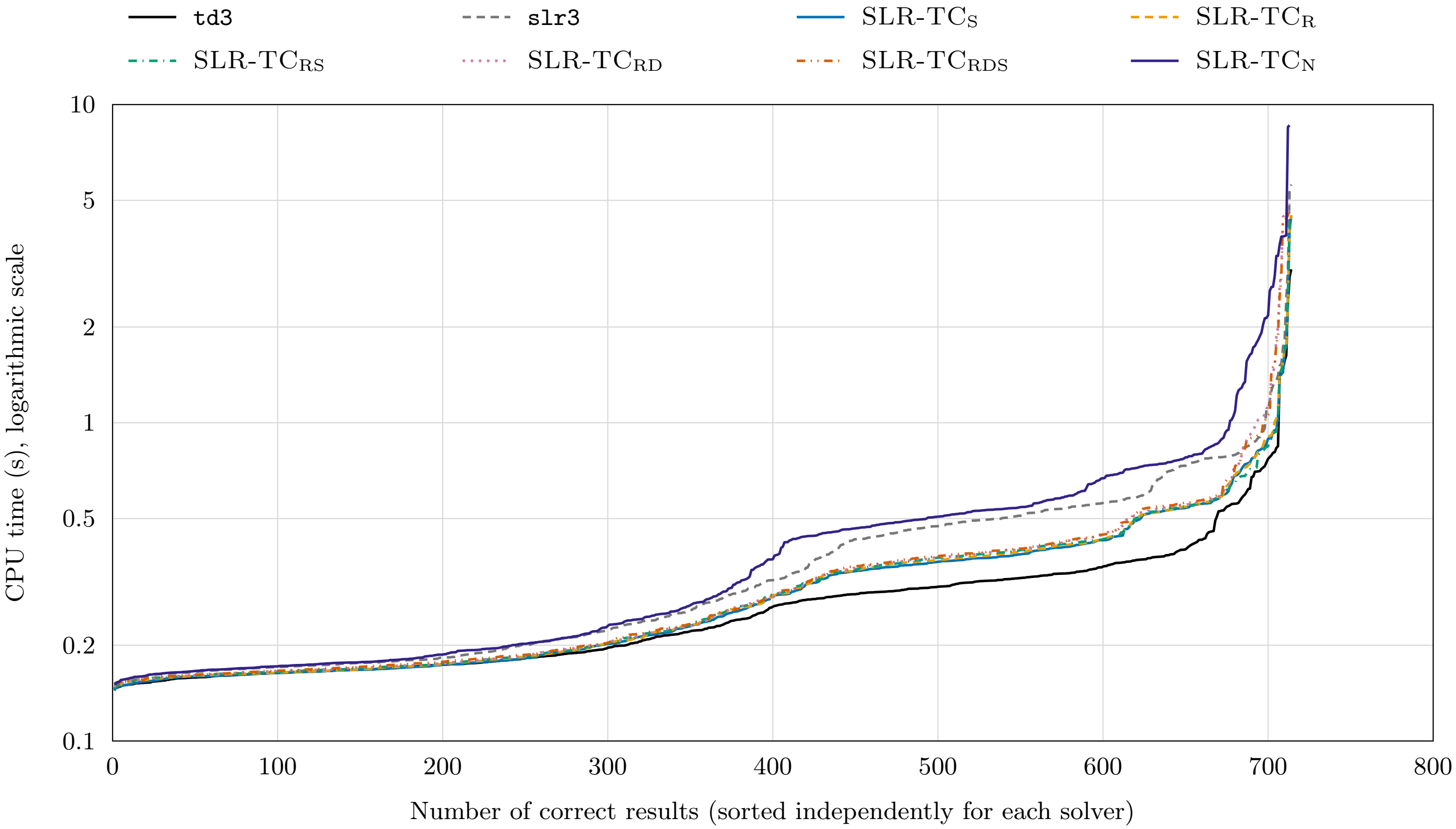}}
  \caption{Correct-result CPU-time quantiles for all \FullTasks{} tasks. Each curve ends at the solver's number of correct results (\FullCorrectMin--\FullCorrectMax{}).
  Results are sorted independently by CPU time: $(k,t)$ means at least $k$ correct verdicts within $t$ seconds per task.
  Unknown and failed runs are excluded. The horizontal axis counts results, not competition scores; witnesses are not validated.}
  \label{fig:correct-quantiles}
\end{figure}
\end{landscape}

%% file: generated/artifact-facts.tex
\newcommand{\ArtifactTasks}{100}
\newcommand{\ArtifactAgreement}{77}
\newcommand{\ArtifactAgreementPercent}{77.0}
\newcommand{\ArtifactCorrectMin}{67}
\newcommand{\ArtifactCorrectMax}{67}
\newcommand{\ArtifactCorrectPercentMin}{67.0}
\newcommand{\ArtifactCorrectPercentMax}{67.0}
\newcommand{\ArtifactMinutes}{36.2}
\newcommand{\ArtifactNOverTD}{1.46}
\newcommand{\ArtifactNOverSLR}{1.03}
\newcommand{\FullTasks}{1030}
\newcommand{\FullAgreement}{828}
\newcommand{\FullAgreementPercent}{80.4}
\newcommand{\FullCorrectMin}{713}
\newcommand{\FullCorrectMax}{714}
\newcommand{\FullCorrectPercentMin}{69.2}
\newcommand{\FullCorrectPercentMax}{69.3}
\newcommand{\FullMinutes}{318.4}
\newcommand{\FullNOverTD}{1.56}
\newcommand{\FullNOverSLR}{1.10}
\newcommand{\RepeatedOutcomeChanges}{0}

%% file: generated/proof-check-facts.tex
\newcommand{\ProofMinutes}{11.48}
\newcommand{\ProofJobs}{1}
\newcommand{\ProofGC}{o=20}
\newcommand{\ProofArchitecture}{x86\_64}
\newcommand{\ProofMachine}{AMD EPYC 7742 64-Core Processor}
\newcommand{\ProofGuestGiB}{31.3}
\newcommand{\ProofContainerGiB}{6.44}
\newcommand{\ProofFiles}{37}
\newcommand{\ProofSlowestFile}{Theorems.v}
\newcommand{\ProofSlowestMinutes}{6.19}
\newcommand{\ProofSlowestGiB}{6.32}

%% file: generated/proof-check-table.tex
\begin{tabular}{@{}l@{\hspace{1.5em}}S[table-format=5.0]@{\hspace{1.5em}}S[table-format=3.2]@{\hspace{1.5em}}S[table-format=4.1]@{}}
\toprule
Component & {Lines} & {Time (s)} & {RSS (MiB)} \\
\midrule
Shared foundations and dependencies & 2809 & 15.11 & 159.2 \\
Simple & 14794 & 27.66 & 299.8 \\
Restarting (all four variants) & 22518 & 76.43 & 856.1 \\
Narrowing fixed point & 45587 & 531.57 & 6471.7 \\
Validation checks & 9991 & 9.91 & 364.5 \\
\midrule
Rocq total (including build overhead) & 95699 & 661.38 & 6471.7 \\
Extraction and OCaml/adapter checks & {--} & 27.40 & 527.2 \\
\bottomrule
\end{tabular}

%% file: generated/artifact-comparison-table.tex
\begingroup\small
\setlength{\tabcolsep}{4pt}
\begin{tabular}{@{}l S[table-format=3.0] S[table-format=3.0] S[table-format=3.0] S[table-format=1.0] S[table-format=1.0] S[table-format=1.2]@{}}
\toprule
Solver & {Correct} & {Unknown} & {Timeout} & {Exception} & {Memory} & {CPU / \texttt{td3}} \\
\midrule
\multicolumn{7}{@{}l}{\textit{Subset run: 100 tasks; 77 agreement tasks}} \\
\texttt{td3} & 67 & 18 & 14 & 1 & 0 & 1.00 \\
\texttt{slr3} & 67 & 10 & 22 & 1 & 0 & 1.41 \\
\simple & 67 & 17 & 15 & 1 & 0 & 1.22 \\
\rbase & 67 & 17 & 15 & 1 & 0 & 1.16 \\
\rside & 67 & 17 & 15 & 1 & 0 & 1.17 \\
\rdead & 67 & 17 & 15 & 1 & 0 & 1.16 \\
\rfull & 67 & 17 & 15 & 1 & 0 & 1.17 \\
\nfixed & 67 & 15 & 17 & 1 & 0 & 1.46 \\
\midrule
\multicolumn{7}{@{}l}{\textit{Full run: 1030 tasks; 828 agreement tasks}} \\
\texttt{td3} & 714 & 182 & 123 & 7 & 4 & 1.00 \\
\texttt{slr3} & 714 & 118 & 187 & 7 & 4 & 1.42 \\
\simple & 714 & 176 & 129 & 7 & 4 & 1.23 \\
\rbase & 714 & 180 & 125 & 7 & 4 & 1.18 \\
\rside & 714 & 180 & 125 & 7 & 4 & 1.19 \\
\rdead & 713 & 179 & 125 & 9 & 4 & 1.23 \\
\rfull & 713 & 179 & 125 & 9 & 4 & 1.23 \\
\nfixed & 713 & 174 & 131 & 8 & 4 & 1.56 \\
\bottomrule
\end{tabular}
\endgroup

%% file: generated/artifact-timing-quantiles.tex
\begin{tikzpicture}[x=0.93cm,y=1cm,font=\fontsize{8}{9}\selectfont]
\definecolor{tdblue}{HTML}{0072B2}
\definecolor{slrorange}{HTML}{D55E00}
\draw[black!20,line width=0.2pt] (2.5089,1.4000) -- (2.5089,7.0000);
\draw[black,line width=0.4pt] (2.5089,1.4000) -- (2.5089,1.3400);
\node[] at (2.5089,1.1200) {$0.5\times$};
\draw[black!20,line width=0.2pt] (3.5974,1.4000) -- (3.5974,7.0000);
\draw[black,line width=0.4pt] (3.5974,1.4000) -- (3.5974,1.3400);
\node[] at (3.5974,1.1200) {$1\times$};
\draw[black!20,line width=0.2pt] (4.6859,1.4000) -- (4.6859,7.0000);
\draw[black,line width=0.4pt] (4.6859,1.4000) -- (4.6859,1.3400);
\node[] at (4.6859,1.1200) {$2\times$};
\draw[black!20,line width=0.2pt] (5.7743,1.4000) -- (5.7743,7.0000);
\draw[black,line width=0.4pt] (5.7743,1.4000) -- (5.7743,1.3400);
\node[] at (5.7743,1.1200) {$4\times$};
\draw[black!65,line width=0.5pt] (3.5974,1.4000) -- (3.5974,7.0000);
\draw[black,line width=0.5pt] (2.0500,1.4000) -- (6.7000,1.4000);
\node[] at (4.3750,7.3800) {Relative to \texttt{td3}};
\draw[tdblue!30,line width=0.4pt] (3.3678,6.7000) -- (4.5638,6.7000);
\draw[tdblue,line width=1pt] (3.4881,6.7000) -- (4.1254,6.7000);
\draw[tdblue,line width=5pt] (3.5891,6.7000) -- (3.8883,6.7000);
\draw[tdblue,fill=white,line width=0.7pt] (3.3678,6.7600) -- (3.4278,6.7000) -- (3.3678,6.6400) -- (3.3078,6.7000) -- cycle;
\draw[tdblue,fill=white,line width=0.7pt] (4.5638,6.7600) -- (4.6238,6.7000) -- (4.5638,6.6400) -- (4.5038,6.7000) -- cycle;
\draw[white,fill=black,line width=0.4pt] (3.6771,6.7000) circle (0.05);
\node[anchor=east] at (1.8500,6.7000) {\simple\;100};
\draw[tdblue!30,line width=0.4pt] (3.0301,6.3400) -- (5.2851,6.3400);
\draw[tdblue,line width=1pt] (3.4828,6.3400) -- (4.2028,6.3400);
\draw[tdblue,line width=5pt] (3.5907,6.3400) -- (3.8874,6.3400);
\draw[tdblue,fill=white,line width=0.7pt] (3.0301,6.4000) -- (3.0901,6.3400) -- (3.0301,6.2800) -- (2.9701,6.3400) -- cycle;
\draw[tdblue,fill=white,line width=0.7pt] (5.2851,6.4000) -- (5.3451,6.3400) -- (5.2851,6.2800) -- (5.2251,6.3400) -- cycle;
\draw[white,fill=black,line width=0.4pt] (3.6786,6.3400) circle (0.05);
\node[anchor=east] at (1.8500,6.3400) {\simple\;all};
\draw[tdblue!30,line width=0.4pt] (3.3881,5.7400) -- (4.2690,5.7400);
\draw[tdblue,line width=1pt] (3.4493,5.7400) -- (4.1185,5.7400);
\draw[tdblue,line width=5pt] (3.5537,5.7400) -- (3.8892,5.7400);
\draw[tdblue,fill=white,line width=0.7pt] (3.3881,5.8000) -- (3.4481,5.7400) -- (3.3881,5.6800) -- (3.3281,5.7400) -- cycle;
\draw[tdblue,fill=white,line width=0.7pt] (4.2690,5.8000) -- (4.3290,5.7400) -- (4.2690,5.6800) -- (4.2090,5.7400) -- cycle;
\draw[white,fill=black,line width=0.4pt] (3.6602,5.7400) circle (0.05);
\node[anchor=east] at (1.8500,5.7400) {\rbase\;100};
\draw[tdblue!30,line width=0.4pt] (2.9995,5.3800) -- (5.0178,5.3800);
\draw[tdblue,line width=1pt] (3.4882,5.3800) -- (4.1959,5.3800);
\draw[tdblue,line width=5pt] (3.5974,5.3800) -- (3.9091,5.3800);
\draw[tdblue,fill=white,line width=0.7pt] (2.9995,5.4400) -- (3.0595,5.3800) -- (2.9995,5.3200) -- (2.9395,5.3800) -- cycle;
\draw[tdblue,fill=white,line width=0.7pt] (5.0178,5.4400) -- (5.0778,5.3800) -- (5.0178,5.3200) -- (4.9578,5.3800) -- cycle;
\draw[white,fill=black,line width=0.4pt] (3.6953,5.3800) circle (0.05);
\node[anchor=east] at (1.8500,5.3800) {\rbase\;all};
\draw[tdblue!30,line width=0.4pt] (3.3914,4.7800) -- (4.3517,4.7800);
\draw[tdblue,line width=1pt] (3.4836,4.7800) -- (4.1695,4.7800);
\draw[tdblue,line width=5pt] (3.5815,4.7800) -- (3.9185,4.7800);
\draw[tdblue,fill=white,line width=0.7pt] (3.3914,4.8400) -- (3.4514,4.7800) -- (3.3914,4.7200) -- (3.3314,4.7800) -- cycle;
\draw[tdblue,fill=white,line width=0.7pt] (4.3517,4.8400) -- (4.4117,4.7800) -- (4.3517,4.7200) -- (4.2917,4.7800) -- cycle;
\draw[white,fill=black,line width=0.4pt] (3.6871,4.7800) circle (0.05);
\node[anchor=east] at (1.8500,4.7800) {\rside\;100};
\draw[tdblue!30,line width=0.4pt] (3.0221,4.4200) -- (4.9726,4.4200);
\draw[tdblue,line width=1pt] (3.4873,4.4200) -- (4.2075,4.4200);
\draw[tdblue,line width=5pt] (3.5987,4.4200) -- (3.9196,4.4200);
\draw[tdblue,fill=white,line width=0.7pt] (3.0221,4.4800) -- (3.0821,4.4200) -- (3.0221,4.3600) -- (2.9621,4.4200) -- cycle;
\draw[tdblue,fill=white,line width=0.7pt] (4.9726,4.4800) -- (5.0326,4.4200) -- (4.9726,4.3600) -- (4.9126,4.4200) -- cycle;
\draw[white,fill=black,line width=0.4pt] (3.7020,4.4200) circle (0.05);
\node[anchor=east] at (1.8500,4.4200) {\rside\;all};
\draw[tdblue!30,line width=0.4pt] (3.3732,3.8200) -- (4.3849,3.8200);
\draw[tdblue,line width=1pt] (3.5011,3.8200) -- (4.1063,3.8200);
\draw[tdblue,line width=5pt] (3.5844,3.8200) -- (3.8993,3.8200);
\draw[tdblue,fill=white,line width=0.7pt] (3.3732,3.8800) -- (3.4332,3.8200) -- (3.3732,3.7600) -- (3.3132,3.8200) -- cycle;
\draw[tdblue,fill=white,line width=0.7pt] (4.3849,3.8800) -- (4.4449,3.8200) -- (4.3849,3.7600) -- (4.3249,3.8200) -- cycle;
\draw[white,fill=black,line width=0.4pt] (3.6601,3.8200) circle (0.05);
\node[anchor=east] at (1.8500,3.8200) {\rdead\;100};
\draw[tdblue!30,line width=0.4pt] (3.0172,3.4600) -- (6.4552,3.4600);
\draw[tdblue,line width=1pt] (3.5015,3.4600) -- (4.2134,3.4600);
\draw[tdblue,line width=5pt] (3.6119,3.4600) -- (3.9569,3.4600);
\draw[tdblue,fill=white,line width=0.7pt] (3.0172,3.5200) -- (3.0772,3.4600) -- (3.0172,3.4000) -- (2.9572,3.4600) -- cycle;
\draw[tdblue,fill=white,line width=0.7pt] (6.4552,3.5200) -- (6.5152,3.4600) -- (6.4552,3.4000) -- (6.3952,3.4600) -- cycle;
\draw[white,fill=black,line width=0.4pt] (3.7162,3.4600) circle (0.05);
\node[anchor=east] at (1.8500,3.4600) {\rdead\;all};
\draw[tdblue!30,line width=0.4pt] (3.3866,2.8600) -- (4.3381,2.8600);
\draw[tdblue,line width=1pt] (3.5006,2.8600) -- (4.1469,2.8600);
\draw[tdblue,line width=5pt] (3.5962,2.8600) -- (3.9379,2.8600);
\draw[tdblue,fill=white,line width=0.7pt] (3.3866,2.9200) -- (3.4466,2.8600) -- (3.3866,2.8000) -- (3.3266,2.8600) -- cycle;
\draw[tdblue,fill=white,line width=0.7pt] (4.3381,2.9200) -- (4.3981,2.8600) -- (4.3381,2.8000) -- (4.2781,2.8600) -- cycle;
\draw[white,fill=black,line width=0.4pt] (3.7240,2.8600) circle (0.05);
\node[anchor=east] at (1.8500,2.8600) {\rfull\;100};
\draw[tdblue!30,line width=0.4pt] (3.0183,2.5000) -- (6.4042,2.5000);
\draw[tdblue,line width=1pt] (3.5088,2.5000) -- (4.2052,2.5000);
\draw[tdblue,line width=5pt] (3.6215,2.5000) -- (3.9562,2.5000);
\draw[tdblue,fill=white,line width=0.7pt] (3.0183,2.5600) -- (3.0783,2.5000) -- (3.0183,2.4400) -- (2.9583,2.5000) -- cycle;
\draw[tdblue,fill=white,line width=0.7pt] (6.4042,2.5600) -- (6.4642,2.5000) -- (6.4042,2.4400) -- (6.3442,2.5000) -- cycle;
\draw[white,fill=black,line width=0.4pt] (3.7165,2.5000) circle (0.05);
\node[anchor=east] at (1.8500,2.5000) {\rfull\;all};
\draw[tdblue!30,line width=0.4pt] (3.4183,1.9000) -- (5.4755,1.9000);
\draw[tdblue,line width=1pt] (3.5866,1.9000) -- (4.7335,1.9000);
\draw[tdblue,line width=5pt] (3.6707,1.9000) -- (4.3498,1.9000);
\draw[tdblue,fill=white,line width=0.7pt] (3.4183,1.9600) -- (3.4783,1.9000) -- (3.4183,1.8400) -- (3.3583,1.9000) -- cycle;
\draw[tdblue,fill=white,line width=0.7pt] (5.4755,1.9600) -- (5.5355,1.9000) -- (5.4755,1.8400) -- (5.4155,1.9000) -- cycle;
\draw[white,fill=black,line width=0.4pt] (3.8667,1.9000) circle (0.05);
\node[anchor=east] at (1.8500,1.9000) {\nfixed\;100};
\draw[tdblue!30,line width=0.4pt] (2.6512,1.5400) -- (6.4237,1.5400);
\draw[tdblue,line width=1pt] (3.5848,1.5400) -- (5.0623,1.5400);
\draw[tdblue,line width=5pt] (3.7119,1.5400) -- (4.3709,1.5400);
\draw[tdblue,fill=white,line width=0.7pt] (2.6512,1.6000) -- (2.7112,1.5400) -- (2.6512,1.4800) -- (2.5912,1.5400) -- cycle;
\draw[tdblue,fill=white,line width=0.7pt] (6.4237,1.6000) -- (6.4837,1.5400) -- (6.4237,1.4800) -- (6.3637,1.5400) -- cycle;
\draw[white,fill=black,line width=0.4pt] (3.8988,1.5400) circle (0.05);
\node[anchor=east] at (1.8500,1.5400) {\nfixed\;all};
\draw[black!20,line width=0.2pt] (7.9089,1.4000) -- (7.9089,7.0000);
\draw[black,line width=0.4pt] (7.9089,1.4000) -- (7.9089,1.3400);
\node[] at (7.9089,1.1200) {$0.5\times$};
\draw[black!20,line width=0.2pt] (8.9974,1.4000) -- (8.9974,7.0000);
\draw[black,line width=0.4pt] (8.9974,1.4000) -- (8.9974,1.3400);
\node[] at (8.9974,1.1200) {$1\times$};
\draw[black!20,line width=0.2pt] (10.0859,1.4000) -- (10.0859,7.0000);
\draw[black,line width=0.4pt] (10.0859,1.4000) -- (10.0859,1.3400);
\node[] at (10.0859,1.1200) {$2\times$};
\draw[black!20,line width=0.2pt] (11.1743,1.4000) -- (11.1743,7.0000);
\draw[black,line width=0.4pt] (11.1743,1.4000) -- (11.1743,1.3400);
\node[] at (11.1743,1.1200) {$4\times$};
\draw[black!65,line width=0.5pt] (8.9974,1.4000) -- (8.9974,7.0000);
\draw[black,line width=0.5pt] (7.4500,1.4000) -- (12.1000,1.4000);
\node[] at (9.7750,7.3800) {Relative to \texttt{slr3}};
\draw[slrorange!30,line width=0.4pt] (8.2836,6.7000) -- (9.1925,6.7000);
\draw[slrorange,line width=1pt] (8.3691,6.7000) -- (9.0099,6.7000);
\draw[slrorange,line width=5pt] (8.5771,6.7000) -- (8.9167,6.7000);
\draw[slrorange,fill=white,line width=0.7pt] (8.2836,6.7600) -- (8.3436,6.7000) -- (8.2836,6.6400) -- (8.2236,6.7000) -- cycle;
\draw[slrorange,fill=white,line width=0.7pt] (9.1925,6.7600) -- (9.2525,6.7000) -- (9.1925,6.6400) -- (9.1325,6.7000) -- cycle;
\draw[white,fill=black,line width=0.4pt] (8.8256,6.7000) circle (0.05);
\draw[slrorange!30,line width=0.4pt] (8.1677,6.3400) -- (9.4463,6.3400);
\draw[slrorange,line width=1pt] (8.4190,6.3400) -- (9.0403,6.3400);
\draw[slrorange,line width=5pt] (8.6334,6.3400) -- (8.9254,6.3400);
\draw[slrorange,fill=white,line width=0.7pt] (8.1677,6.4000) -- (8.2277,6.3400) -- (8.1677,6.2800) -- (8.1077,6.3400) -- cycle;
\draw[slrorange,fill=white,line width=0.7pt] (9.4463,6.4000) -- (9.5063,6.3400) -- (9.4463,6.2800) -- (9.3863,6.3400) -- cycle;
\draw[white,fill=black,line width=0.4pt] (8.8285,6.3400) circle (0.05);
\draw[slrorange!30,line width=0.4pt] (8.2388,5.7400) -- (9.0411,5.7400);
\draw[slrorange,line width=1pt] (8.3802,5.7400) -- (8.9950,5.7400);
\draw[slrorange,line width=5pt] (8.5689,5.7400) -- (8.9116,5.7400);
\draw[slrorange,fill=white,line width=0.7pt] (8.2388,5.8000) -- (8.2988,5.7400) -- (8.2388,5.6800) -- (8.1788,5.7400) -- cycle;
\draw[slrorange,fill=white,line width=0.7pt] (9.0411,5.8000) -- (9.1011,5.7400) -- (9.0411,5.6800) -- (8.9811,5.7400) -- cycle;
\draw[white,fill=black,line width=0.4pt] (8.7956,5.7400) circle (0.05);
\draw[slrorange!30,line width=0.4pt] (8.1949,5.3800) -- (9.6093,5.3800);
\draw[slrorange,line width=1pt] (8.4246,5.3800) -- (9.0497,5.3800);
\draw[slrorange,line width=5pt] (8.6364,5.3800) -- (8.9328,5.3800);
\draw[slrorange,fill=white,line width=0.7pt] (8.1949,5.4400) -- (8.2549,5.3800) -- (8.1949,5.3200) -- (8.1349,5.3800) -- cycle;
\draw[slrorange,fill=white,line width=0.7pt] (9.6093,5.4400) -- (9.6693,5.3800) -- (9.6093,5.3200) -- (9.5493,5.3800) -- cycle;
\draw[white,fill=black,line width=0.4pt] (8.8161,5.3800) circle (0.05);
\draw[slrorange!30,line width=0.4pt] (8.2750,4.7800) -- (9.1265,4.7800);
\draw[slrorange,line width=1pt] (8.4077,4.7800) -- (9.0271,4.7800);
\draw[slrorange,line width=5pt] (8.6033,4.7800) -- (8.9167,4.7800);
\draw[slrorange,fill=white,line width=0.7pt] (8.2750,4.8400) -- (8.3350,4.7800) -- (8.2750,4.7200) -- (8.2150,4.7800) -- cycle;
\draw[slrorange,fill=white,line width=0.7pt] (9.1265,4.8400) -- (9.1865,4.7800) -- (9.1265,4.7200) -- (9.0665,4.7800) -- cycle;
\draw[white,fill=black,line width=0.4pt] (8.8091,4.7800) circle (0.05);
\draw[slrorange!30,line width=0.4pt] (8.1892,4.4200) -- (9.4071,4.4200);
\draw[slrorange,line width=1pt] (8.4363,4.4200) -- (9.0624,4.4200);
\draw[slrorange,line width=5pt] (8.6428,4.4200) -- (8.9358,4.4200);
\draw[slrorange,fill=white,line width=0.7pt] (8.1892,4.4800) -- (8.2492,4.4200) -- (8.1892,4.3600) -- (8.1292,4.4200) -- cycle;
\draw[slrorange,fill=white,line width=0.7pt] (9.4071,4.4800) -- (9.4671,4.4200) -- (9.4071,4.3600) -- (9.3471,4.4200) -- cycle;
\draw[white,fill=black,line width=0.4pt] (8.8252,4.4200) circle (0.05);
\draw[slrorange!30,line width=0.4pt] (8.3050,3.8200) -- (9.0895,3.8200);
\draw[slrorange,line width=1pt] (8.4063,3.8200) -- (8.9988,3.8200);
\draw[slrorange,line width=5pt] (8.6034,3.8200) -- (8.9254,3.8200);
\draw[slrorange,fill=white,line width=0.7pt] (8.3050,3.8800) -- (8.3650,3.8200) -- (8.3050,3.7600) -- (8.2450,3.8200) -- cycle;
\draw[slrorange,fill=white,line width=0.7pt] (9.0895,3.8800) -- (9.1495,3.8200) -- (9.0895,3.7600) -- (9.0295,3.8200) -- cycle;
\draw[white,fill=black,line width=0.4pt] (8.8424,3.8200) circle (0.05);
\draw[slrorange!30,line width=0.4pt] (8.0627,3.4600) -- (11.9912,3.4600);
\draw[slrorange,line width=1pt] (8.4388,3.4600) -- (9.0605,3.4600);
\draw[slrorange,line width=5pt] (8.6471,3.4600) -- (8.9464,3.4600);
\draw[slrorange,fill=white,line width=0.7pt] (8.0627,3.5200) -- (8.1227,3.4600) -- (8.0627,3.4000) -- (8.0027,3.4600) -- cycle;
\draw[slrorange,fill=white,line width=0.7pt] (11.9912,3.5200) -- (12.0512,3.4600) -- (11.9912,3.4000) -- (11.9312,3.4600) -- cycle;
\draw[white,fill=black,line width=0.4pt] (8.8318,3.4600) circle (0.05);
\draw[slrorange!30,line width=0.4pt] (8.3079,2.8600) -- (9.1721,2.8600);
\draw[slrorange,line width=1pt] (8.4008,2.8600) -- (9.0921,2.8600);
\draw[slrorange,line width=5pt] (8.6177,2.8600) -- (8.9479,2.8600);
\draw[slrorange,fill=white,line width=0.7pt] (8.3079,2.9200) -- (8.3679,2.8600) -- (8.3079,2.8000) -- (8.2479,2.8600) -- cycle;
\draw[slrorange,fill=white,line width=0.7pt] (9.1721,2.9200) -- (9.2321,2.8600) -- (9.1721,2.8000) -- (9.1121,2.8600) -- cycle;
\draw[white,fill=black,line width=0.4pt] (8.8191,2.8600) circle (0.05);
\draw[slrorange!30,line width=0.4pt] (8.0480,2.5000) -- (11.9402,2.5000);
\draw[slrorange,line width=1pt] (8.4551,2.5000) -- (9.0693,2.5000);
\draw[slrorange,line width=5pt] (8.6573,2.5000) -- (8.9519,2.5000);
\draw[slrorange,fill=white,line width=0.7pt] (8.0480,2.5600) -- (8.1080,2.5000) -- (8.0480,2.4400) -- (7.9880,2.5000) -- cycle;
\draw[slrorange,fill=white,line width=0.7pt] (11.9402,2.5600) -- (12.0002,2.5000) -- (11.9402,2.4400) -- (11.8802,2.5000) -- cycle;
\draw[white,fill=black,line width=0.4pt] (8.8419,2.5000) circle (0.05);
\draw[slrorange!30,line width=0.4pt] (8.7409,1.9000) -- (10.4946,1.9000);
\draw[slrorange,line width=1pt] (8.8026,1.9000) -- (9.2765,1.9000);
\draw[slrorange,line width=5pt] (8.9210,1.9000) -- (9.0929,1.9000);
\draw[slrorange,fill=white,line width=0.7pt] (8.7409,1.9600) -- (8.8009,1.9000) -- (8.7409,1.8400) -- (8.6809,1.9000) -- cycle;
\draw[slrorange,fill=white,line width=0.7pt] (10.4946,1.9600) -- (10.5546,1.9000) -- (10.4946,1.8400) -- (10.4346,1.9000) -- cycle;
\draw[white,fill=black,line width=0.4pt] (8.9997,1.9000) circle (0.05);
\draw[slrorange!30,line width=0.4pt] (7.5588,1.5400) -- (11.7294,1.5400);
\draw[slrorange,line width=1pt] (8.8086,1.5400) -- (9.9935,1.5400);
\draw[slrorange,line width=5pt] (8.9409,1.5400) -- (9.0997,1.5400);
\draw[slrorange,fill=white,line width=0.7pt] (7.5588,1.6000) -- (7.6188,1.5400) -- (7.5588,1.4800) -- (7.4988,1.5400) -- cycle;
\draw[slrorange,fill=white,line width=0.7pt] (11.7294,1.6000) -- (11.7894,1.5400) -- (11.7294,1.4800) -- (11.6694,1.5400) -- cycle;
\draw[white,fill=black,line width=0.4pt] (9.0099,1.5400) circle (0.05);
\begin{scope}[yshift=1.70cm]
\fill (1.5,6.32) circle (0.05);
\node[anchor=west] at (1.7000,6.3200) {Median};
\draw[black!60,line width=5pt] (3.5000,6.3200) -- (3.8500,6.3200);
\node[anchor=west] at (4.0500,6.3200) {25--75\%};
\draw[black!60,line width=1pt] (6.1000,6.3200) -- (6.4500,6.3200);
\node[anchor=west] at (6.6500,6.3200) {5--95\%};
\draw[black!60,fill=white] (8.6,6.38) -- (8.66,6.32) -- (8.6,6.26) -- (8.54,6.32) -- cycle;
\node[anchor=west] at (8.8000,6.3200) {Min/max};
\end{scope}
\node[] at (6.6500,0.5700) {Faster $\leftarrow$ CPU-time ratio $\rightarrow$ Slower};
\node[] at (6.6500,0.0800) {Variant / baseline; logarithmic scale; $1\times$ = equal time};
\end{tikzpicture}

%% file: adapter-assumptions.tex
\clearpage
\section{Practical Assumptions of the Goblint Adapters}
\label{sec:adapter-assumptions}

The theorems discussed in the paper concern the Rocq machines instantiated with lawful client operations.
Extraction erases the proofs of those laws; OCaml module signatures retain only the operations and types.
The reference collections use lists for sets, maps, and ordered queues (\sourceFile{rocq/common/Collections.v}).
The generic library and the Goblint adapter solvers use extracted callback control with separately implemented mutable state operations---these are not verified substitutions performed by extraction.
Thus, applying the machine results to an adapter or library requires both lawful client operations and correspondence between these implementations.
The latter has not been proved.

\subsection{Client laws and the scope of the results}

\paragraph{Domain and updates.}
OCaml domain and update implementations must satisfy the laws of Section~\ref{sec:update-laws}, including the natural-number update credit.
These contracts are defined in \sourceFile{rocq/common/Assumptions.v}; extraction erases their proofs, and OCaml types do not enforce them.

\paragraph{Transfers and finite support.}
Callbacks must represent a fixed transfer computation: for the same sequence of read answers, evaluation has the same direct result and observable read, side-effect, and spawn behavior.
Callbacks must finish, invoke solver operations synchronously, and obtain all analysis-relevant dependencies through those operations.
Memoization is compatible with this model only when it preserves that behavior, including dependency registration.
There must be a finite set containing the roots and every possible read, side-effect, and spawn target, including targets selected after any possible read answer.
A finite set observed in one run alone does not establish this premise.
Total correctness does not require monotone transfer functions, but it does require these conditions and the domain and update laws above.
It establishes a post-solution of the supplied constraints; soundness of those constraints for C programs is a separate analysis obligation.

\paragraph{Additional precision laws.}
The precision results require the additional laws of Section~\ref{sec:precision}.
Join updates on a constructive finite-height domain provide the proved instance; the widening-based benchmark configurations are not thereby claimed to return least solutions.
The narrowing-fixpoint theorem instantiates the zero-copy policy in \sourceFile{rocq/common/BoxUpdate.v}.
The Goblint versions instead use \sourceAt{ocaml/adapters/goblint/generated/slrtc_nfp_update.ml}{61}{\texttt{CopyUpdate}}, with two initial copies before the widening/narrowing box.
Extending the fixed-point proof to these copy phases remains separate from validating the mutable adapter; the benchmark configuration is not a mechanized instance of that precision theorem.

\subsection{Replacement data structures}

\paragraph{Identity, maps, and sets.}
The solver adapters use Goblint's variable hash tables for stores, ranks, dependency sets, and source-indexed contributions; sets are tables with unit values.
Key equality must represent the same unknown identity everywhere, and equal keys must have equal hashes.
Hashes may collide, but equality and hashes must remain stable while a key is stored.
Lookup must return the latest binding; replacement must change only that key, removal must remove it, and clearing must empty the table.
Iteration must enumerate the current bindings without missing or stale entries.
In particular, the formal map law makes an update replace exactly one value in the multiset enumerated by the map.
This matters when joining side contributions: an overwritten contribution must not remain in the aggregate.
No particular hash iteration order is required for joins, whose results are equivalent under permutation.
Order-sensitive publication histories are maintained separately and must retain their specified order.

\paragraph{Mutable state and value equivalence.}
Table, record, and array mutation must implement the corresponding functional state changes without modifying unrelated entries or retained evaluation state.
Cached aggregates, phase bookkeeping, and skipped equivalent writes must preserve the same semantics.
Domain values shared by stores, cells, and suspended evaluations must remain observationally unchanged unless explicitly replaced; destructive domain operations must provide equivalent isolation.
The narrowing adapter checks mutual ordering directly, with physical identity as a shortcut.
These requirements prevent representation differences from either hiding semantic changes or creating spurious changes unsupported by the update credit.

\paragraph{Ranks and worklists.}
A hash table assigns each newly encountered unknown a fresh consecutive rank, and a \texttt{Dynarray} stores its associated metadata at that index.
Ranks must remain stable and injective, and array growth must preserve existing entries.
The registered adapters use the bitmap worklist from \sourceFile{ocaml/runtime/rank_worklist_bitmap.ml}, not an extracted verified queue.
Together with the queued flags, it must represent exactly the pending ranks, suppress duplicate insertion, and return and remove the greatest pending rank, reporting emptiness exactly.
The bitmap summaries, cached maximum, and metadata must remain consistent.

\subsection{Integration and runtime boundary}

Goblint's initial values are joined per unknown and retained as constant contributions in every subsequent candidate.
The effective roots are the requested roots followed by the initial-value unknowns, with work from each new seed drained before proceeding.
The associated constraints therefore include these constants.
Every call starts with fresh solver state and ignores incremental \texttt{old\_data}.
The registration wrapper then runs Goblint's standard postprocessing, which is outside the machine theorems.

The extraction directives, generated control (including its representation casts), adapter generators, OCaml compiler and runtime, and collection implementations are trusted implementation components.
Rocq naturals become bounded OCaml integers; ranks, counters, bitmap indices and capacity calculations must stay within their supported ranges, and array accesses must be valid.
The evaluated adapters use a 64-bit OCaml runtime.
The adapters use recursive host calls and a seed-draining fuel bound of \texttt{max\_int}; the existence of sufficient mathematical fuel guarantees neither that bound nor sufficient stack or memory.
Exceptions, timeouts, and resource exhaustion are not successful solver returns.

The differential tests compare the narrowing adapter against the full extracted machine on regression and generated systems, including initial values and alternative update policies (\sourceDir{tests/goblint/narrowing_fixed_point/}).
The Simple and Restarting examples in \sourceDir{examples/} provide extraction smoke checks.
These checks only provide implementation evidence, not a proof of the collection replacements, client laws, or adapter refinement.